\documentclass[fleqn,usenatbib]{mnras}

\usepackage{newtxtext,newtxmath}

\DeclareRobustCommand{\VAN}[3]{#2}
\let\VANthebibliography\thebibliography
\def\thebibliography{\DeclareRobustCommand{\VAN}[3]{##3}\VANthebibliography}

\usepackage{lipsum} 
\usepackage{orcidlink}
\usepackage{amsmath}
\usepackage{verbatim}
\usepackage{mathrsfs}
\usepackage{amsfonts}
\usepackage{latexsym}
\usepackage{epsfig}
\usepackage{color}
\usepackage[dvipsnames]{xcolor}
\usepackage{graphicx,subfigure}
\usepackage{units}
\usepackage{envmath}
\usepackage{multirow}
\usepackage{ctable}
\usepackage{soul}
\usepackage[T1]{fontenc}
\usepackage{adjustbox}
\usepackage{float}

\definecolor{orange}{rgb}{0.9,0.45,0}

\def\part_n{\partial_\perp}

\title[A Varying Electron-Mass Solution]{A Varying Electron-Mass Solution to the $H_0$ and Neutrino-Mass Tensions}

\author[Cheng et al.]{
Hanyu Cheng$^{1,2}$
\thanks{E-mail: chenghanyu@sjtu.edu.cn},
Eleonora Di Valentino$^{3}$
\thanks{E-mail: e.divalentino@sheffield.ac.uk},
Luis A. Anchordoqui$^{4}$
\thanks{E-mail: luis.anchordoqui@gmail.com},
Jens Chluba$^{5}$
\thanks{E-mail: jens.chluba@manchester.ac.uk}\\
$^{1}$Tsung-Dao Lee Institute \& School of Physics and Astronomy, Shanghai Jiao Tong University, Shanghai 201210, China\\
$^{2}$Key Laboratory for Particle Astrophysics and Cosmology (MOE) \& Shanghai Key Laboratory for Particle Physics and Cosmology,\\
Shanghai Jiao Tong University, Shanghai 200240, China\\
$^{3}$School of Mathematical and Physical Sciences,
University of Sheffield, Hounsfield Road,
Sheffield S3 7RH, United Kingdom\\
$^{4}$Department of Physics and Astronomy, Lehman College, City University of New York, NY 10468, USA\\
$^{5}$Jodrell Bank Centre for Astrophysics, Department of Physics and Astronomy, The University of Manchester, Manchester M13 9PL, UK
}

\date{Accepted XXX. Received YYY; in original form ZZZ}
\pubyear{\the\year{}}

\begin{document}
\label{firstpage}
\pagerange{\pageref{firstpage}--\pageref{lastpage}}
\maketitle


\begin{abstract}
We investigate whether a larger electron mass at recombination can provide a common solution to the Hubble tension and the preference for a negative effective neutrino mass found in some analyses of cosmic microwave background (CMB) and DESI data. We analyse Planck, ACT, and SPT measurements together with DESI DR2 baryon acoustic oscillations, DES-Dovekie supernovae, and the local $H_0$ measurement from the Local Distance Network (H0DN). A larger electron mass shortens the sound horizon, allowing the DESI distances to accommodate both a higher $H_0$ and a larger positive neutrino mass. Even in flat geometry, the resulting mass bounds are compatible with oscillation measurements for either ordering. When curvature is also free, the $H_0$ inferred from CMB+DESI alone agrees with H0DN at about the $2\sigma$ level, although including supernovae leaves a larger residual discrepancy. For the full Planck-based combination of CMB, DESI, supernovae, and H0DN, the Bayesian evidence is higher for the curved varying-$m_e$ model than for flat $\Lambda{\rm CDM}+\sum m_\nu$. In the curved model, the joint fit gives an electron mass at recombination above its present laboratory value and a nonzero neutrino mass sum, $\sum m_\nu=0.25^{+0.10}_{-0.13}\,{\rm eV}$, with zero excluded at $95\%$ credibility. The strength of the mass preference depends on the CMB likelihood. These results identify a change in recombination physics that can address both tensions while retaining a cosmological constant.
\end{abstract}


\section{Introduction}

Over the past decade, increasingly precise measurements of the cosmic microwave background (CMB) and large-scale structure have subjected the standard cosmological model, based on a cosmological constant $\Lambda$ and cold dark matter ($\Lambda$CDM), to a series of stringent observational tests~\citep{Abdalla:2022yfr,CosmoVerseNetwork:2025alb}. Among the most persistent challenges is the discrepancy between early- and late-Universe determinations of the present expansion rate, the Hubble constant $H_0$~\citep{Verde:2019ivm,DiValentino:2021izs}. The CMB accurately measures the angle subtended by the sound horizon at photon decoupling. Within flat $\Lambda$CDM, the physical baryon and matter densities inferred from the acoustic peaks calibrate this ruler, allowing the distance to last scattering and hence $H_0$ to be inferred. The \textit{Planck} collaboration obtains $H_0=67.4\pm0.5~{\rm km\,s^{-1}\,Mpc^{-1}}$ in this framework~\citep{Planck:2018vyg}, in agreement with independent measurements of the primary CMB anisotropies from the Atacama Cosmology Telescope (ACT) and the South Pole Telescope (SPT)~\citep{ACT:2025fju,SPT-3G:2025bzu}. On the local side, the SH0ES distance ladder, which uses Cepheids to calibrate Type Ia supernovae (SNe Ia), gives $H_0=73.04\pm1.04~{\rm km\,s^{-1}\,Mpc^{-1}}$, approximately $5\sigma$ above the \textit{Planck} inference~\citep{Riess:2021jrx}. More recently, the Local Distance Network (H0DN) has combined multiple local distance indicators, accounting for their shared calibrations and covariances, to obtain $H_0=73.50\pm0.81~{\rm km\,s^{-1}\,Mpc^{-1}}$~\citep{H0DN:2025lyy}. Compared with the joint SPT, \textit{Planck}, and ACT determination of $H_0=67.24\pm0.35~{\rm km\,s^{-1}\,Mpc^{-1}}$ in flat $\Lambda$CDM, this corresponds to a $7.1\sigma$ discrepancy~\citep{SPT-3G:2025bzu,H0DN:2025lyy}.

Baryon acoustic oscillation (BAO) measurements connect the acoustic scale established in the early Universe to the subsequent expansion history. The Dark Energy Spectroscopic Instrument (DESI) has measured BAO using galaxies, quasars, and the Lyman-$\alpha$ forest over $0.1<z<4.2$, first with Data Release 1 (DR1) and subsequently with the larger DR2 sample, reaching sub-percent precision when measurements are combined~\citep{DESI:2024mwx,DESI:2025zgx}. The BAO ruler is the comoving sound horizon at the baryon drag epoch, $r_d$, which is closely related to the sound horizon at photon decoupling. Transverse and radial BAO constrain $D_M(z)/r_d$ and $D_H(z)/r_d$, respectively, where $D_M$ is the transverse comoving distance and $D_H=c/H(z)$. Measurements at several redshifts therefore constrain both the shape of the expansion history and the product $H_0r_d$. For a given expansion history, a smaller $r_d$ allows a larger $H_0$. This dependence makes BAO particularly informative for models that change the calibration of the acoustic ruler at recombination.

The DESI BAO measurements alone are well described by flat $\Lambda$CDM, although the preferred matter density is mildly displaced from the CMB inference~\citep{DESI:2025zgx}. How the two datasets are reconciled depends on which assumptions of flat $\Lambda$CDM are relaxed. Allowing the spatial curvature parameter $\Omega_k$ to vary, the \textit{Planck} 2018 primary CMB spectra favoured a closed Universe ($\Omega_k<0$), a preference associated with the excess smoothing of the acoustic peaks~\citep{DiValentino:2019qzk,Handley:2019tkm}. The joint CMB-SPA and DESI DR2 analysis instead gives $\Omega_k=0.0026\pm0.0011$ in $\Lambda{\rm CDM}+\Omega_k$, corresponding to a $2.4\sigma$ preference for an open Universe. In this combination, positive $\Omega_k$ allows the CMB fit to accommodate the lower matter fraction preferred by DESI~\citep{SPT-3G:2025bzu}.

If spatial flatness is retained and the dark-energy equation of state is allowed to evolve as $w(a)=w_0+w_a(1-a)$~\citep{Chevallier:2000qy,Linder:2002et}, the combined DESI and CMB data favour departures from a cosmological constant~\citep{DESI:2025zgx}. The indication strengthens upon including SN Ia distances, which constrain the relative expansion history independently of the sound-horizon calibration. With DESI DR2 BAO and CMB data, the updated DES-Dovekie, Union3.1, and corrected Pantheon+ analyses give a $3.2$--$3.4\sigma$ preference for dynamical dark energy within flat $w_0w_a$CDM, with closer agreement among the supernova compilations than in the original DR2 analysis~\citep{DESI:2025zgx,DES:2025sig,Hoyt:2026fve}.

A further consequence of combining DESI BAO with CMB observations is the emergence of a cosmological neutrino-mass tension~\citep{Jiang:2024viw,Elbers:2025vlz}. While relativistic, neutrinos contribute to the radiation density and affect the evolution of gravitational potentials. After becoming non-relativistic, they contribute to the matter density and alter the late-time expansion rate, while their free streaming suppresses the growth of structure on scales smaller than the free-streaming length~\citep{Lesgourgues:2006nd,Wong:2011ip,Lattanzi:2017ubx,DiValentino:2024xsv}. CMB lensing and low-redshift distance measurements thus constrain the total neutrino mass, $\sum m_\nu$, through complementary effects on growth and geometry. Within flat $\Lambda{\rm CDM}+\sum m_\nu$, assuming three degenerate masses and a non-negative mass sum, DESI DR2 BAO combined with CMB data from \textit{Planck} and ACT give $\sum m_\nu<0.064~{\rm eV}$ at $95\%$ confidence~\citep{Elbers:2025vlz}. Other combinations of CMB and late-time probes yield still tighter bounds~\citep{Jiang:2024viw}. Oscillation measurements require at least two massive neutrinos and imply minimum sums of approximately $0.06~{\rm eV}$ for normal ordering and $0.10~{\rm eV}$ for inverted ordering~\citep{Esteban:2024eli,Capozzi:2025wyn}. The DESI DR2 limit therefore leaves only a narrow interval above the normal-ordering floor and already lies below the inverted-ordering floor. For some dataset combinations, the cosmological upper limit falls below even the minimum for normal ordering.

The origin of these tight bounds can be examined by extending an effective neutrino-mass parameter into the formally negative region. Several analyses find that its posterior then peaks at negative values, indicating that the data favour changes in geometry or clustering opposite to those produced by increasing the physical neutrino mass in $\Lambda$CDM~\citep{Loverde:2024nfi,Craig:2024tky,Green:2024xbb,Naredo-Tuero:2024sgf,Elbers:2024sha}. The location of this peak depends on the adopted CMB and low-redshift likelihoods and on the assumed cosmological model. In particular, DESI distances can pull the inferred matter fraction down, while the CMB lensing measurements constrain how much suppression of structure growth can be accommodated. A signed effective mass provides a diagnostic of how the model reconciles these requirements~\citep{Elbers:2025vlz,Kibris:2026cqq}.

The indication of dynamical dark energy has motivated studies of whether changing the late-time expansion history can bring the mass posterior back towards positive values. Dark energy and massive neutrinos both affect the distances used to connect the CMB acoustic scale to low-redshift observations, and the response depends on how the dark-energy density evolves over the redshifts probed by BAO, supernovae, and CMB lensing. For example, one-parameter models that lower the dark-energy density at higher redshifts can substantially shift the effective-mass posterior, whereas the thawing scenarios examined in \citet{Yang:2026yaq} retain a preference for negative values. A sign-switching cosmological constant can also shift the posterior peak to positive masses, even after DES-Dovekie supernovae are included, by modifying the expansion rate at intermediate redshifts while preserving the fit to low-redshift BAO distances~\citep{Kibris:2026cqq}. Dark-sector interactions have met with mixed success. The phenomenological interacting dark-energy models with constant equations of state examined by \citet{Yang:2026qon} continue to favour negative effective masses, whereas exponentially coupled quintessence can restore consistency with the normal-ordering floor within $2\sigma$ without requiring the scalar-field equation of state to cross the phantom divide~\citep{Li:2026mbh}. In the latter case, the interaction changes both the evolution of the cold-dark-matter density and the growth of its perturbations, so the mass constraint reflects the combined response of the primary CMB, distances, and lensing.

The connection to the Hubble tension involves a further question: how does the inferred neutrino mass respond when the data favour a higher $H_0$? In flat $\Lambda{\rm CDM}+\sum m_\nu$, the CMB acoustic-scale constraint gives rise to the familiar anticorrelation between these parameters. For sub-eV neutrinos, increasing $\sum m_\nu$ raises the late-time matter density and reduces the distance to last scattering at fixed $H_0$, with little change in the sound horizon. A lower $H_0$ can compensate for this change in distance. Consequently, imposing a high local value of $H_0$ generally tightens the upper bound on $\sum m_\nu$. The sign of this correlation is itself model dependent. In an analysis allowing the dark-energy equation of state, the effective number of relativistic species, and the running of the scalar spectral index to vary simultaneously, \citet{DiValentino:2021imh} found little correlation between $H_0$ and $\sum m_\nu$ from ACT or SPT combined with WMAP and an optical-depth prior. Adding BAO produced a positive correlation, so that higher values of $H_0$ favoured larger neutrino masses. This motivates examining how a change to recombination physics affects the same correlation while retaining a cosmological constant.

Among the proposals to alleviate the Hubble tension, modifications before or during recombination can raise the inferred $H_0$ by reducing the comoving sound horizon~\citep{Knox:2019rjx,Schoneberg:2021qvd}. A minimal realization allows the electron mass at recombination, $m_e$, to differ from its present laboratory value, $m_{e,0}$~\citep{Hart:2017ndk,Hart:2019dxi,Sekiguchi:2020teg,Hart:2021kad}. At fixed fine-structure constant, the hydrogen binding energy scales approximately as $B_1\propto m_e$, while the Thomson cross-section scales as $\sigma_T\propto m_e^{-2}$. A larger $m_e$ therefore favours the formation of neutral hydrogen at a higher temperature and changes the photon scattering rate, shifting photon decoupling to higher redshift~\citep{Hart:2017ndk,Hart:2019dxi}. With less time for acoustic waves to propagate, the comoving sound horizon at last scattering, $r_s(z_*)$, is smaller. The observed angular acoustic scale, $\theta_*=r_s(z_*)/D_M(z_*)$, can then be preserved with a smaller comoving distance to last scattering and hence a higher inferred $H_0$~\citep{Sekiguchi:2020teg}. The associated shift in the drag horizon $r_d$ changes the calibration of the BAO distances as well. {\tt ModRec} takes a complementary approach by reconstructing the free electron fraction as a function of redshift~\citep{Lynch:2024gmp,Lynch:2024hzh},which has recently been applied to models with dynamical dark energy \citep{Reeves2026DDE}.

A varying electron mass thus connects the Hubble tension and the DESI neutrino-mass bound through a common dependence on the acoustic ruler~\citep{Sekiguchi:2020teg,Seto:2024cgo,Toda:2024ncp}. Recent work combining a varying $m_e$ with dynamical dark energy has shown that changes in recombination physics can shift both the preferred late-time expansion history and the inferred $H_0$~\citep{Smith:2025icl}. Spatial curvature provides a further degree of freedom because it changes the relation between radial and transverse comoving distances, allowing a different sound horizon at the same observed acoustic angle~\citep{Sekiguchi:2020teg,Seto:2024cgo}. The $H_0$ World Cup analysis explored the varying-$m_e$ model with a free neutrino mass sum in both flat and curved geometries, identifying a CMB degeneracy along which $m_e$, $H_0$, and $\sum m_\nu$ can increase together~\citep{Schoneberg:2026vaf}. BAO and SNe Ia help break this degeneracy in complementary ways. BAO constrain $r_d H_0$ and the redshift dependence of distances, while uncalibrated supernovae constrain the late-time matter fraction $\Omega_m$ through relative luminosity distances. Their combination is particularly relevant for massive neutrinos. Writing $\omega_i=\Omega_i h^2$ and $h=H_0/(100~{\rm km\,s^{-1}\,Mpc^{-1}})$, the present baryon and cold-dark-matter fraction is $\Omega_{cb}=(\omega_b+\omega_c)/h^2$. The difference $\Omega_m-\Omega_{cb}$ is the present neutrino density parameter $\Omega_\nu$. A change in the sound-horizon calibration can therefore affect the inferred neutrino mass even when the low-redshift data tightly constrain the total matter fraction. A parallel, independent analysis by
\citet{Giare:2026prep} extends the neutrino-mass parameter
into the formally negative region and compares the effects
of a varying electron mass and early dark energy (EDE).
Despite yielding comparable values of $H_0$, only the
varying-electron-mass scenario reverses the preference for
negative effective neutrino masses upon inclusion of the
SH0ES calibration.

In this paper, we focus on the physical
region $\sum m_\nu \geq 0$ and investigate how robust the
preference for a nonzero neutrino mass is to the choice
of cosmological datasets, CMB likelihoods, and assumptions
about spatial curvature. We compare flat
$\Lambda$CDM+$\sum m_\nu$ with two extensions.
In the first, we allow $m_e/m_{e,0}$ to vary while retaining spatial flatness. In the second, we also allow spatial curvature to vary. All three models retain a cosmological constant and a free, non-negative sum of neutrino masses. We fix the present CMB temperature $T_0$ to its measured value~\citep{Fixsen:2009ug} and sample $\sum m_\nu$ as the seventh cosmological parameter of the reference model, assuming $\sum m_\nu\geq 0$. The two extensions therefore add one and two parameters, respectively. We combine CMB temperature, polarization, and lensing measurements with DESI DR2 BAO, DES-Dovekie supernovae, or both, and analyse each combination with and without the H0DN constraint. We find that allowing $m_e$ to vary reverses the marginal correlation between $H_0$ and $\sum m_\nu$, even in flat geometry and before the local $H_0$ measurement is included. The origin of the reversal is visible in the joint posterior. Within narrow intervals of $m_e/m_{e,0}$, the usual anticorrelation persists. Across these intervals, however, a larger $m_e$ favours a shorter acoustic ruler and a higher $H_0$. The resulting decrease in $\Omega_{cb}$ leaves room for a larger neutrino contribution to the matter density inferred from late-time distances. Marginalising over $m_e$ consequently yields a positive correlation, and adding H0DN shifts the mass posterior towards larger positive values. We quantify how this shift depends on the CMB likelihood, the information supplied by BAO and supernovae, and the additional geometric freedom afforded by curvature.

The remainder of this paper is organized as follows. In Section~\ref{sec:model}, we introduce the cosmological models and discuss a string-theory motivation for electron-mass variation in D-brane models with split fermions, together with a string-theoretic perspective on spatial curvature. Section~\ref{sec:methodology} describes our numerical implementation, priors, observational datasets, and methods for parameter inference and model comparison. In Section~\ref{sec:results}, we examine how a varying electron mass changes the late-time matter budget and the $H_0$--$\sum m_\nu$ correlation, how supernovae constrain the matter fraction, and how the mass posterior responds to the local $H_0$ measurement. We then assess the role of spatial curvature and the extent to which DESI distances constrain a shortened sound horizon. We present our conclusions in Section~\ref{sec:conclusions}.

\section{The cosmological models}
\label{sec:model}

In this section, we define the cosmological frameworks analysed throughout this work to test how early-universe electron mass variations and spatial curvature affect neutrino mass constraints. The standard flat $\Lambda$CDM baseline fixes the sum of neutrino masses at $\sum m_\nu=0.06\,{\rm eV}$. For the neutrino-mass analysis, we use flat $\Lambda{\rm CDM}+\sum m_\nu$ as the reference model and compare it with two minimal extensions, denoted $m_e$ and $m_e+\Omega_k$ in our figures and tables. The first extension allows the electron mass at recombination to differ from its present-day value, while the second also allows the spatial curvature parameter $\Omega_k$ to vary. The reference model and both extensions retain a cosmological constant and treat $\sum m_\nu$ as a free parameter. Varying $m_e$ changes the calibration of the sound horizon as a standard ruler, while spatial curvature changes the relation between radial and transverse comoving distances. Both extensions therefore modify the parameter degeneracies that govern the inferred $\sum m_\nu$. We begin by motivating both extensions from a string-theoretic perspective.

\subsection{Varying electron mass}

A central challenge in constructing viable models of a varying electron mass is evading stringent laboratory and astrophysical bounds on variations of the fine-structure constant $\alpha$~\citep{Barrow:2005qf,Martins:2017yxk,Hart:2019dxi}. In conventional four-dimensional (4D) grand unified frameworks, gauge coupling unification ties $\alpha$ to the strong coupling $\alpha_s$ and the QCD confinement scale $\Lambda_{\rm QCD}$, linking variations in the proton-to-electron mass ratio $\mu \equiv m_p/m_e$ to those in $\alpha$ via $|\Delta\mu/\mu| \sim \mathcal{O}(10\text{--}40)\,|\Delta\alpha/\alpha|$ in representative models~\citep{Langacker:2001td,Calmet:2001nu}. Because atomic clock comparisons constrain the present-day drift rate at the level of $10^{-18}~{\rm yr}^{-1}$~\citep{Lange:2020cul} and CMB observations constrain the fractional shift in $\alpha$ since recombination at the level of a few parts in $10^3$~\citep{Planck:2014ylh,Hart:2019dxi}, a mechanism that keeps $\alpha$ and $\Lambda_{\rm QCD}$ fixed while permitting the electron mass $m_e$ to vary dynamically can accommodate a significant variation in $\mu$.\footnote{Here, $\Delta\alpha/\alpha \equiv [\alpha(z)-\alpha_0]/\alpha_0$ denotes the dimensionless fractional shift between a cosmological epoch at redshift $z$ and the present-day value $\alpha_0$, whereas $(\dot{\alpha}/\alpha)_0 \equiv \alpha_0^{-1}(d\alpha/dt)_0$ denotes the present-day fractional drift rate. These quantities are related by integrating the time-dependent fractional drift rate over the corresponding lookback time interval $\Delta t$, such that $\ln(1+\Delta\alpha/\alpha)=-\int_{t_0-\Delta t}^{t_0}(\dot{\alpha}/\alpha)\,dt$.}

Higher-dimensional string compactifications with D-branes provide a natural geometric realization of this decoupling. Because gauge bosons and chiral matter can originate from distinct open-string sectors, the scalar moduli controlling the gauge kinetic functions can be separated from the moduli determining the Yukawa couplings~\citep{Blumenhagen:2006ci}. For example, within a D-brane realization of the Swampland-motivated dark dimension framework, the Standard Model (SM) resides on a localized lower-dimensional D-brane embedded in a five-dimensional spacetime with a micron-scale extra dimension of radius $R \sim \Lambda^{-1/4}$, where $\Lambda \sim 10^{-120}$ is the observed vacuum energy density in reduced Planck units~\citep{Montero:2022prj}. In this setup, we assume that the dilaton, which controls the local string coupling, is stabilized by background fluxes and that the radion, which controls the size of the large extra dimension, is stabilized independently at a value corresponding to a micron-scale radius. With $\alpha$, $\Lambda_{\rm QCD}$, the bulk gravitational scales, and $m_p$ held fixed, any variation in $\mu \equiv m_p/m_e$ arises purely from a dynamical electron mass. The field responsible for this variation must also satisfy bounds on long-range fifth forces on ordinary matter.

To realize a selective variation of $m_e$ alone, the localized SM brane can be endowed with a microscopic internal thickness $L$ (a split-fermion ``fat brane'' profile), stabilized independently by heavy local domain-wall dynamics within the 5D effective field theory window $M_5^{-1} \ll L \ll R$~\citep{Dvali:1996xe,Arkani-Hamed:1999ylh,Davies:2007xr}. For example, an inverse thickness $L^{-1} \sim 10^7\text{--}10^8~{\rm GeV}$ sits comfortably above multi-TeV collider limits and, if it sets the gauge Kaluza--Klein mass scale, at or above the $\sim 10^3\text{--}10^4~{\rm TeV}$ scale required to suppress tree-level flavor-changing neutral currents from Kaluza--Klein gauge modes~\citep{Delgado:1999sv}. This inverse thickness remains well below the fundamental quantum-gravity cutoff $M_5 \sim 10^9\text{--}10^{10}~{\rm GeV}$~\citep{Montero:2022prj}, while $L$ itself is over fifteen orders of magnitude smaller than the micron-scale radius $R$. Inside this internal structure, the Higgs field, all quark doublets and singlets, and the left-handed lepton doublets remain pinned at fixed positions, so that, with the gauge sector held fixed, quark masses, nucleon masses ($m_p$, $m_n$), and weak-isospin couplings remain constant at tree level. Meanwhile, the right-handed charged-lepton singlets are localized at spatially separated coordinates across the fat brane to generate the charged-lepton mass hierarchy ($m_e \ll m_\mu \ll m_\tau$). While the right-handed muon and tau singlets are pinned at distinct loci governed by heavier, stabilized bulk parameters, an ultralight scalar field $\phi$ associated exclusively with the local position of the right-handed electron singlet gently shifts its spatial overlap with the fixed Higgs and left-handed electron profiles. Because $\phi$ is localized to the electron's coordinate slice and has exponentially suppressed wavefunction overlap with the spatially separated muon and tau states, it generates a scalar-dependent electron mass $m_e(\phi)$ (and hence a varying $\mu$) while leaving $m_\mu$ and $m_\tau$ effectively unchanged. Finally, because the left-handed lepton doublets themselves remain unshifted, their overlap with SM-singlet right-handed neutrinos propagating in the larger micron-sized fifth dimension is likewise undisturbed, preserving naturally small neutrino masses and large mixing angles without inducing appreciable charged-lepton flavor violation, provided the $\phi$ coupling is aligned with the electron mass eigenstate~\citep{Dienes:1998sb,Dvali:1999cn,Arkani-Hamed:1998wuz}. Furthermore, cosmological consistency~\citep{Abazajian:2000hw} requires the right-handed bulk neutrinos to carry a Majorana mass, which must in turn satisfy the~\citet{Anchordoqui:2026ret} bound of $\gtrsim 100~\text{GeV}$ to prevent the overproduction of Kaluza–Klein modes in the early universe.

Two theoretical caveats apply to this construction. First, while $\alpha$ is decoupled from $\phi$ at tree level, quantum fluctuations of the electron induce a suppressed one-loop QED threshold correction, $\Delta\alpha/\alpha \simeq [2\alpha/(3\pi)]\,(\Delta m_e/m_e) \sim 10^{-3}\,(\Delta m_e/m_e)$, for a fixed high-energy coupling~\citep{Dent:2003dk}. For a percent-level shift in $m_e$ at recombination, this corresponds to $\Delta\alpha/\alpha \sim 10^{-5}$, well below CMB limits. The loop suppression similarly relaxes present-day atomic-clock constraints on $\dot{\phi}$ inferred from a drift in $\alpha$, although direct clock bounds on the drift of $\mu$ and equivalence-principle bounds on the scalar coupling to electrons still apply. Second, in a strictly one-dimensional flat split-fermion profile, real localization wavefunctions and real bulk Yukawa couplings yield a real CKM quark mixing matrix. Reproducing the observed CKM CP-violating phase therefore requires complex phases in the bulk Yukawa couplings or localization profiles. In the presence of such phases, extending the internal fat-brane geometry to a higher-dimensional transverse submanifold can allow sufficient CP violation while reproducing the quark masses and mixing angles~\citep{Branco:2000rb,Kaplan:2001ga}.

The electron mass controls both atomic energy scales and photon scattering during recombination. At fixed fine-structure constant $\alpha$, hydrogenic binding energies scale approximately as $E_i\propto m_e$, whereas the Thomson cross section obeys $\sigma_T\propto m_e^{-2}$. Varying $m_e$ therefore affects the recombination redshift, the ionization history and photon diffusion~\citep{Hart:2017ndk,Hart:2019dxi}. The associated acoustic scaling and its combination with curvature have been studied as a way to change the ruler inferred from the CMB~\citep{Sekiguchi:2020teg,Schoneberg:2024ynd}.

We fit the ratio $m_e/m_{e,0}$, where $m_{e,0}$ is the laboratory value, and hold $\alpha$ fixed. We use the instantaneous transition in CLASS~\citep{Lesgourgues:2011re,Blas:2011rf}. The ratio $m_e/m_{e,0}$ takes its fitted value at $z>50$ and is unity at $z\leq 50$. Our predictions use HyRec~\citep{Ali-Haimoud:2010hou} with the atomic rates and Thomson cross section evaluated for this electron mass. We expect similar results with {\tt CosmoRec}~\citep{Chluba:2010ca}, which was originally used to validate the treatment of the effects of varying fundamental constants on recombination and the CMB~\citep{Hart:2017ndk}.

\subsection{Spatial curvature}

Spatial curvature extends the flat background through the parameter
\begin{equation}
  \Omega_k=-\frac{kc^2}{a_0^2 H_0^2},
  \label{eq:curvature}
\end{equation}
where $k$ is the spatial curvature constant and $a_0=1$. A value $\Omega_k<0$ describes a closed Universe, and $\Omega_k>0$ describes an open Universe. Observational indications of departures from spatial flatness have motivated tests of both possibilities~\citep{DiValentino:2022fjm,DiValentino:2026uua}. In addition to the preference for a closed Universe in the \textit{Planck} 2018 primary CMB spectra~\citep{DiValentino:2019qzk,Handley:2019tkm}, a CMB-independent analysis of full-shape galaxy clustering found a roughly $2\sigma$ preference for $\Omega_k<0$ when adopting a BBN prior on $\Omega_bh^2$ and fixing $n_s$~\citep{Glanville:2022xes}. The joint CMB-SPA and DESI DR2 analysis favours the opposite sign, illustrating the dependence of the inferred curvature on the data combination~\citep{SPT-3G:2025bzu}. Curvature contributes to the expansion history and changes the mapping from radial to transverse comoving distance. It therefore extends the CMB geometric degeneracy. \citet{Sekiguchi:2020igz} studied the neutrino mass bound and its relation to $H_0$ with free curvature, both with fixed $m_e$ and with a varying $m_e$.

Beyond its geometric role in cosmological observations, spatial curvature shapes the dynamics of late-time cosmic acceleration~\citep{Andriot:2023wvg,Andriot:2024jsh}. In string-inspired dark energy models driven by rolling scalar fields, achieving sustained accelerated expansion in a spatially flat Universe typically requires the scalar potential to be sufficiently flat. Introducing negative spatial curvature ($k=-1$) alters the expansion history by increasing the Hubble friction on the evolving field at fixed energy density~\citep{vandenHoogen:1999qq,Gosenca:2015qha,Marconnet:2022fmx,Andriot:2023wvg}. This curvature-assisted mechanism enables prolonged cosmic acceleration even when the underlying potential is relatively steep, opening a broader class of stringy quintessence realizations, some of which are consistent with recent late-time expansion data~\citep{Andriot:2024jsh,Bhattacharya:2024kxp,Anchordoqui:2026hys}. Conversely, positive spatial curvature ($k=+1$) works against expansion and can lead to eventual recollapse~\citep{Gosenca:2015qha}. De Sitter compactifications are obstructed by classical supergravity no-go theorems under specific assumptions~\citep{Maldacena:2000mw}, while certain accelerating open-universe solutions avoid future cosmological event horizons~\citep{Marconnet:2022fmx,Andriot:2023wvg}.

\section{Methodology}
\label{sec:methodology}

\subsection{Numerical implementation and priors}

We use Cobaya~\citep{Torrado:2020dgo} to sample the cosmological parameters and CLASS~\citep{Lesgourgues:2011re,Blas:2011rf} to compute the theoretical predictions. In all models, we sample six parameters: $\ln(10^{10}A_s)$ and $n_s$, where $A_s$ and $n_s$ are the amplitude and spectral index of the primordial curvature power spectrum, respectively, $100\theta_s$, where $\theta_s$ is the angle subtended by the comoving sound horizon at photon decoupling, the physical baryon and cold dark matter densities $\Omega_b h^2$ and $\Omega_c h^2$, and the Thomson optical depth to reionization $\tau_{\rm reio}$. Here, $h\equiv H_0/(100\,\mathrm{km\,s^{-1}\,Mpc^{-1}})$, and $\theta_s=r_s(z_*)/D_M(z_*)$, where $r_s(z_*)$ and $D_M(z_*)$ are the comoving sound horizon and transverse comoving distance at the redshift of photon decoupling, $z_*$. The two varying-electron-mass extensions also sample $m_e/m_{e,0}$, the ratio of the electron mass at recombination to its present-day value, and the curved extension additionally samples the present-day spatial curvature parameter $\Omega_k$. Table~\ref{tab:priors} lists the uniform priors on the sampled cosmological parameters.

We derive the Hubble constant $H_0$, the comoving sound horizon at the baryon drag epoch $r_d$, the present-day total matter fraction $\Omega_m$ and the fluctuation amplitude $\sigma_8$. Here, $\sigma_8$ is the root-mean-square linear matter density contrast at the present epoch, smoothed with a spherical top-hat window of radius $8h^{-1}\,\mathrm{Mpc}$. We also report $S_8=\sigma_8\sqrt{\Omega_m/0.3}$.

In the fits with free $\sum m_\nu$, we assume three degenerate massive neutrinos, each with mass $m_i=(\sum m_\nu)/3$, where $\sum m_\nu$ is the total neutrino mass~\citep{Herold:2024nvk}. In CLASS, we represent them by a single non-cold relic species with degeneracy 3 and temperature $T_{\rm ncdm}=0.71611$ in units of the photon temperature. We set $N_{\rm ur}=0.00441$ for the remaining ultra-relativistic component. The standard flat $\Lambda$CDM baseline fixes $\sum m_\nu=0.06\,\mathrm{eV}$. For the neutrino-mass constraints, we sample $\sum m_\nu$ with a uniform prior over $[0,30]\,\mathrm{eV}$ in the flat $\Lambda$CDM+$\sum m_\nu$ fit and in both varying-electron-mass extensions, without imposing a lower bound from oscillation measurements. We assume adiabatic scalar initial conditions and use the revised Halofit prescription~\citep{Takahashi:2012em} to compute the nonlinear matter power spectrum.

\begin{table}
\centering
\begin{tabular}{@{}lcl@{}}
\toprule
Parameter & Prior & Models \\
\midrule
$\Omega_{\rm b}h^2$ & $\mathcal{U}(0.005,0.1)$ & All models \\
$\Omega_{\rm c}h^2$ & $\mathcal{U}(0.001,0.99)$ & All models \\
$100\theta_{\rm s}$ & $\mathcal{U}(0.5,10)$ & All models \\
$\tau_{\rm reio}$ & $\mathcal{U}(0.01,0.8)$ & All models \\
$n_{\rm s}$ & $\mathcal{U}(0.8,1.2)$ & All models \\
$\ln(10^{10}A_{\rm s})$ & $\mathcal{U}(1.61,3.91)$ & All models \\
$\sum m_\nu$ (eV) & $\mathcal{U}(0,30)$ & All models \\
$m_e/m_{e,0}$ & $\mathcal{U}(0.8,1.2)$ & $m_e$ and $m_e+\Omega_k$ \\
$\Omega_k$ & $\mathcal{U}(-0.3,0.3)$ & $m_e+\Omega_k$ \\
\bottomrule
\end{tabular}
\caption{Priors on the sampled cosmological parameters. $\mathcal{U}(a,b)$ denotes a uniform prior over the interval $[a,b]$.}
\label{tab:priors}
\end{table}

\subsection{Data}

We constrain the cosmological models using two alternative combinations of CMB measurements, together with BAO distances, Type Ia supernovae, and the local measurement of $H_0$. We use the following dataset labels throughout the analysis.

\begin{itemize}

\item \textbf{Planck CMB measurements (CMB).}
At low multipoles ($2\leq\ell\leq29$), we use the \textit{Planck} 2018 \texttt{Commander} likelihood for temperature ($TT$) and the \texttt{SimAll} likelihood for $E$-mode polarization ($EE$). At higher multipoles, we use the full \texttt{Plik} likelihood for the $TT$, $TE$, and $EE$ power spectra~\citep{Planck:2019nip}. We also include the CMB lensing reconstruction from the \textit{Planck} PR4/NPIPE maps~\citep{Carron:2022eyg}.

\item \textbf{Combined SPT, Planck, and ACT measurements (SPA).}
We combine the low-multipole \textit{Planck} $TT$ and $EE$ likelihoods with the primary CMB measurements from \textit{Planck}, ACT DR6, and SPT-3G D1 at higher multipoles. The high-multipole \textit{Planck} data enter through the \texttt{PlanckActCut} likelihood, based on \texttt{Plik-lite}, which retains $TT$ through $\ell=1000$ and $TE$ and $EE$ through $\ell=600$~\citep{Planck:2019nip}. For ACT and SPT, we use the ACT DR6 primary CMB likelihood (v1.0)~\citep{AtacamaCosmologyTelescope:2025blo} and the SPT-3G D1 primary CMB likelihood (v0 lite)~\citep{SPT-3G:2025bzu} through \texttt{candl}~\citep{Balkenhol:2024sbv}. We adopt the multipole cuts and theory settings specified in the ACT release and use a common calibration parameter for \textit{Planck} and ACT, $A_{\rm Planck}=A_{\rm ACT}$, in all SPA analyses. For CMB lensing, we include the joint ACT DR6 and \textit{Planck} lensing likelihood~\citep{ACT:2023dou,ACT:2023kun} and the lensing component of the March 2025 SPT MUSE release~\citep{SPT-3G:2024atg}.

\item \textbf{Baryon acoustic oscillations (DESI).}
We use the BAO measurements from the second data release of the Dark Energy Spectroscopic Instrument (DESI DR2), together with the covariance matrix provided by the collaboration~\citep{DESI:2025zgx,DESI:2025zpo}. The measurements use bright galaxies, luminous red galaxies, emission-line galaxies, quasars, and the Lyman-$\alpha$ forest, spanning seven effective redshifts from $z_{\rm eff}=0.295$ to $2.33$. The lowest-redshift sample provides the isotropic distance ratio $D_V/r_d$, while the other six provide the transverse and radial distance ratios $D_M/r_d$ and $D_H/r_d$, respectively.

\item \textbf{Type Ia supernovae (DESDVK).}
We use DES-Dovekie, a reanalysis of the photometrically classified five-year Dark Energy Survey supernova sample with an updated photometric calibration. Including the nearby supernova sample, the compilation contains 1,820 supernovae~\citep{DES:2025sig}. We use the released inverse covariance matrix, which includes statistical and systematic uncertainties, and analytically marginalize over the overall magnitude offset. The supernova likelihood therefore constrains relative luminosity distances.

\item \textbf{Local Hubble constant measurement (H0DN).}
We use the baseline measurement from the Local Distance Network (H0DN) Collaboration, which combines multiple local distance indicators while accounting for shared calibrations and their correlations~\citep{H0DN:2025lyy}. We implement this measurement as a Gaussian constraint on the Hubble constant, $H_0=73.50\pm0.81\,\mathrm{km\,s^{-1}\,Mpc^{-1}}$.

\end{itemize}

For each cosmological model, we combine either CMB or SPA with DESI alone, DESDVK alone, or DESI and DESDVK together. We analyse each of these six combinations both with and without H0DN.

\subsection{Posterior constraints and model comparison}

We assess the convergence of the Markov chains using the multivariate Gelman--Rubin diagnostic~\citep{Gelman:1992zz}, which compares the variation between chains with the variation within each chain. All runs satisfy our convergence criterion of $R-1<0.02$. We then use \texttt{GetDist}~\citep{Lewis:2019xzd} to obtain the marginalized parameter constraints and joint credible contours from the converged chains.

To assess whether the data favour a varying electron mass, either alone or in combination with spatial curvature, we compare each extension $M$ with the flat $\Lambda{\rm CDM}+\sum m_\nu$ reference model using the same data combination. We perform this comparison separately with and without H0DN to determine how the local measurement of $H_0$ affects the relative support for the models. We first quantify the change in fit through
\begin{equation}
  \Delta\chi^2_{\min,\Lambda\mathrm{CDM}}
  = \chi^2_{\min,M}-\chi^2_{\min,\Lambda\mathrm{CDM}},
\end{equation}
where the subscript $\Lambda\mathrm{CDM}$ denotes the flat reference fit with $\sum m_\nu$ free, and $\chi^2_{\min}$ is the minimum sampled total $\chi^2$ from Cobaya after discarding the first 50\% of each chain. A negative value indicates that the extension provides a better fit at its best sampled point, which may occupy only a small region of the parameter space allowed by the priors.

To account for how well each model fits the data across its parameter space, we also compute the Bayesian evidence~\citep{Trotta:2008qt},
\begin{equation}
  Z_M = \int \mathcal{L}(D\mid\boldsymbol{\theta},M)\,
             \pi(\boldsymbol{\theta}\mid M)\,
             \mathrm{d}\boldsymbol{\theta},
\end{equation}
where $D$ denotes the data, $\boldsymbol{\theta}$ contains all sampled cosmological and nuisance parameters, and $\pi(\boldsymbol{\theta}\mid M)$ is their joint prior density. Since the evidence averages the likelihood over the adopted priors, an extension can improve the best fit yet have lower evidence if that improvement is confined to a sufficiently narrow range of its additional parameters. We report the logarithm of the Bayes factor,
\begin{equation}
  \Delta\ln Z_{\Lambda\mathrm{CDM}}
  = \ln Z_M-\ln Z_{\Lambda\mathrm{CDM}},
\end{equation}
where $Z_{\Lambda\mathrm{CDM}}$ is the evidence for the flat $\Lambda{\rm CDM}+\sum m_\nu$ reference model fitted to the same data. Positive values favour the extension, and negative values favour the reference model. We estimate the evidence for each model from its posterior samples using the learned harmonic mean estimator of \citet{Polanska:2024arc}, with a RealNVP normalising flow to learn the target density used by the estimator. The calculation uses the original posterior density, including the nuisance priors.

\begin{table*}
\centering
\small
\setlength{\tabcolsep}{4pt}
\renewcommand{\arraystretch}{1.23}
\resizebox{\textwidth}{!}{%
\begin{tabular}{@{}lcccccc@{}}
\toprule
\textbf{Parameter} & \shortstack{\textbf{CMB}\\\textbf{+DESI}} & \shortstack{\textbf{CMB}\\\textbf{+DESDVK}} & \shortstack{\textbf{CMB}\\\textbf{+DESI+DESDVK}} & \shortstack{\textbf{SPA}\\\textbf{+DESI}} & \shortstack{\textbf{SPA}\\\textbf{+DESDVK}} & \shortstack{\textbf{SPA}\\\textbf{+DESI+DESDVK}} \\
\midrule
$\Omega_{\rm b}h^2$ & $0.02251\pm 0.00012$ & $0.02232\pm 0.00014$ & $0.02248\pm 0.00013$ & $0.022464\pm 0.000091$ & $0.022372\pm 0.000094$ & $0.022454\pm 0.000092$ \\
$\Omega_{\rm c}h^2$ & $0.11801\pm 0.00067$ & $0.1204\pm 0.0011$ & $0.11832\pm 0.00065$ & $0.11823\pm 0.00062$ & $0.12053\pm 0.00094$ & $0.11847\pm 0.00063$ \\
$100\theta_{\rm s}$ & $1.04204\pm 0.00026$ & $1.04180\pm 0.00028$ & $1.04201\pm 0.00028$ & $1.04175\pm 0.00023$ & $1.04161\pm 0.00023$ & $1.04174\pm 0.00022$ \\
$\tau_{\rm reio}$ & $0.0578^{+0.0064}_{-0.0072}$ & $0.0533\pm 0.0076$ & $0.0568\pm 0.0069$ & $0.0616^{+0.0061}_{-0.0072}$ & $0.0556\pm 0.0072$ & $0.0608^{+0.0063}_{-0.0073}$ \\
$n_{\rm s}$ & $0.9694\pm 0.0033$ & $0.9633\pm 0.0039$ & $0.9686\pm 0.0032$ & $0.9727\pm 0.0030$ & $0.9676\pm 0.0033$ & $0.9723\pm 0.0029$ \\
$\ln(10^{10}A_{\rm s})$ & $3.047^{+0.013}_{-0.014}$ & $3.043\pm 0.015$ & $3.046^{+0.013}_{-0.014}$ & $3.058^{+0.011}_{-0.013}$ & $3.050\pm 0.014$ & $3.056^{+0.011}_{-0.013}$ \\
$\sum m_\nu$ (eV) & $<0.072$ & $0.11^{+0.028}_{-0.10}$ & $<0.079$ & $<0.056$ & $<0.20$ & $<0.060$ \\
\midrule
$H_0$ ($\mathrm{km\,s^{-1}\,Mpc^{-1}}$) & $68.57\pm 0.30$ & $66.79^{+0.96}_{-0.69}$ & $68.40\pm 0.30$ & $68.41\pm 0.27$ & $66.87^{+0.83}_{-0.57}$ & $68.29\pm 0.26$ \\
$r_{\rm d}$ (Mpc) & $147.49\pm 0.20$ & $147.06\pm 0.25$ & $147.44\pm 0.20$ & $147.48\pm 0.18$ & $146.97\pm 0.23$ & $147.43\pm 0.19$ \\
$\sigma_8$ & $0.8144^{+0.0070}_{-0.0063}$ & $0.802^{+0.018}_{-0.010}$ & $0.8143^{+0.0074}_{-0.0060}$ & $0.8219\pm 0.0051$ & $0.810^{+0.013}_{-0.0079}$ & $0.8214^{+0.0054}_{-0.0048}$ \\
$S_8$ & $0.8137\pm 0.0083$ & $0.832\pm 0.012$ & $0.8165\pm 0.0082$ & $0.8234\pm 0.0063$ & $0.8388\pm 0.0082$ & $0.8252\pm 0.0064$ \\
$\Omega_{\rm m}$ & $0.2995\pm 0.0037$ & $0.3227^{+0.0089}_{-0.013}$ & $0.3016^{+0.0034}_{-0.0038}$ & $0.3012\pm 0.0035$ & $0.3219^{+0.0074}_{-0.011}$ & $0.3028\pm 0.0035$ \\
\bottomrule
\end{tabular}%
}
\caption{Marginalised constraints on the parameters of the flat $\Lambda{\rm CDM}+\sum m_\nu$ model for the six data combinations without H0DN. We report posterior means and $68\%$ credible intervals, or $95\%$ upper limits for one-sided constraints.}
\label{tab:constraints-lcdm-no-h0dn}
\end{table*}

\begin{table*}
\centering
\small
\setlength{\tabcolsep}{4pt}
\renewcommand{\arraystretch}{1.23}
\resizebox{\textwidth}{!}{%
\begin{tabular}{@{}lcccccc@{}}
\toprule
\textbf{Parameter} & \shortstack{\textbf{CMB}\\\textbf{+DESI}} & \shortstack{\textbf{CMB}\\\textbf{+DESDVK}} & \shortstack{\textbf{CMB}\\\textbf{+DESI+DESDVK}} & \shortstack{\textbf{SPA}\\\textbf{+DESI}} & \shortstack{\textbf{SPA}\\\textbf{+DESDVK}} & \shortstack{\textbf{SPA}\\\textbf{+DESI+DESDVK}} \\
\midrule
$\Omega_{\rm b}h^2$ & $0.02265\pm 0.00012$ & $0.02265\pm 0.00013$ & $0.02262\pm 0.00013$ & $0.022539^{+0.000098}_{-0.000086}$ & $0.022518\pm 0.000092$ & $0.022519\pm 0.000092$ \\
$\Omega_{\rm c}h^2$ & $0.11701\pm 0.00064$ & $0.11699\pm 0.00093$ & $0.11731\pm 0.00062$ & $0.11729\pm 0.00060$ & $0.11776\pm 0.00088$ & $0.11757\pm 0.00061$ \\
$100\theta_{\rm s}$ & $1.04216\pm 0.00027$ & $1.04217\pm 0.00028$ & $1.04215\pm 0.00028$ & $1.04185\pm 0.00022$ & $1.04182\pm 0.00023$ & $1.04184\pm 0.00023$ \\
$\tau_{\rm reio}$ & $0.0610^{+0.0068}_{-0.0078}$ & $0.0611^{+0.0069}_{-0.0082}$ & $0.0602\pm 0.0073$ & $0.0666\pm 0.0068$ & $0.0643^{+0.0068}_{-0.0077}$ & $0.0650^{+0.0065}_{-0.0077}$ \\
$n_{\rm s}$ & $0.9721\pm 0.0033$ & $0.9722\pm 0.0038$ & $0.9713\pm 0.0034$ & $0.9749\pm 0.0029$ & $0.9737\pm 0.0032$ & $0.9742\pm 0.0031$ \\
$\ln(10^{10}A_{\rm s})$ & $3.053\pm 0.014$ & $3.053^{+0.013}_{-0.016}$ & $3.051\pm 0.015$ & $3.066\pm 0.012$ & $3.063^{+0.012}_{-0.014}$ & $3.064^{+0.012}_{-0.013}$ \\
$\sum m_\nu$ (eV) & $<0.050$ & $<0.052$ & $<0.053$ & $<0.037$ & $<0.044$ & $<0.043$ \\
\midrule
$H_0$ ($\mathrm{km\,s^{-1}\,Mpc^{-1}}$) & $69.18\pm 0.29$ & $69.18\pm 0.45$ & $69.02\pm 0.28$ & $68.91\pm 0.25$ & $68.69\pm 0.38$ & $68.77\pm 0.25$ \\
$r_{\rm d}$ (Mpc) & $147.60\pm 0.19$ & $147.61\pm 0.23$ & $147.56\pm 0.19$ & $147.65\pm 0.18$ & $147.55\pm 0.23$ & $147.60\pm 0.18$ \\
$\sigma_8$ & $0.8153\pm 0.0064$ & $0.8152\pm 0.0066$ & $0.8155\pm 0.0067$ & $0.8238\pm 0.0049$ & $0.8232\pm 0.0050$ & $0.8233\pm 0.0051$ \\
$S_8$ & $0.8046\pm 0.0081$ & $0.805\pm 0.010$ & $0.8075\pm 0.0081$ & $0.8167\pm 0.0063$ & $0.8200\pm 0.0078$ & $0.8185\pm 0.0064$ \\
$\Omega_{\rm m}$ & $0.2922\pm 0.0035$ & $0.2922\pm 0.0055$ & $0.2942\pm 0.0033$ & $0.2948\pm 0.0033$ & $0.2977\pm 0.0050$ & $0.2966\pm 0.0033$ \\
\bottomrule
\end{tabular}%
}
\caption{As in Table~\ref{tab:constraints-lcdm-no-h0dn}, with the H0DN prior on $H_0$ included in each fit.}
\label{tab:constraints-lcdm-with-h0dn}
\end{table*}

\begin{table*}
\centering
\small
\setlength{\tabcolsep}{4pt}
\renewcommand{\arraystretch}{1.23}
\resizebox{\textwidth}{!}{%
\begin{tabular}{@{}lcccccc@{}}
\toprule
\textbf{Parameter} & \shortstack{\textbf{CMB}\\\textbf{+DESI}} & \shortstack{\textbf{CMB}\\\textbf{+DESDVK}} & \shortstack{\textbf{CMB}\\\textbf{+DESI+DESDVK}} & \shortstack{\textbf{SPA}\\\textbf{+DESI}} & \shortstack{\textbf{SPA}\\\textbf{+DESDVK}} & \shortstack{\textbf{SPA}\\\textbf{+DESI+DESDVK}} \\
\midrule
$\Omega_{\rm b}h^2$ & $0.02263^{+0.00014}_{-0.00017}$ & $0.02216\pm 0.00023$ & $0.02260^{+0.00014}_{-0.00017}$ & $0.02266^{+0.00013}_{-0.00016}$ & $0.02217^{+0.00020}_{-0.00023}$ & $0.02263^{+0.00012}_{-0.00016}$ \\
$\Omega_{\rm c}h^2$ & $0.1213^{+0.0018}_{-0.0022}$ & $0.1187^{+0.0021}_{-0.0023}$ & $0.1212^{+0.0019}_{-0.0023}$ & $0.1215^{+0.0015}_{-0.0017}$ & $0.1188^{+0.0017}_{-0.0020}$ & $0.1214^{+0.0015}_{-0.0018}$ \\
$100\theta_{\rm s}$ & $1.04187\pm 0.00029$ & $1.04185\pm 0.00029$ & $1.04188\pm 0.00029$ & $1.04165\pm 0.00024$ & $1.04163^{+0.00024}_{-0.00022}$ & $1.04165\pm 0.00023$ \\
$\tau_{\rm reio}$ & $0.0546\pm 0.0073$ & $0.0532\pm 0.0074$ & $0.0548\pm 0.0074$ & $0.0566^{+0.0061}_{-0.0073}$ & $0.0555^{+0.0064}_{-0.0074}$ & $0.0568\pm 0.0074$ \\
$n_{\rm s}$ & $0.9650\pm 0.0042$ & $0.9646\pm 0.0042$ & $0.9650\pm 0.0041$ & $0.9693\pm 0.0033$ & $0.9685\pm 0.0034$ & $0.9691\pm 0.0034$ \\
$\ln(10^{10}A_{\rm s})$ & $3.045\pm 0.014$ & $3.041\pm 0.015$ & $3.046\pm 0.015$ & $3.052^{+0.012}_{-0.013}$ & $3.048^{+0.012}_{-0.014}$ & $3.052^{+0.012}_{-0.014}$ \\
$m_e/m_{e,0}$ & $1.0119^{+0.0055}_{-0.0084}$ & $0.9911^{+0.0099}_{-0.011}$ & $1.0108^{+0.0059}_{-0.0086}$ & $1.0117^{+0.0049}_{-0.0066}$ & $0.9900^{+0.0087}_{-0.010}$ & $1.0108^{+0.0046}_{-0.0068}$ \\
$\sum m_\nu$ (eV) & $<0.22$ & $<0.21$ & $<0.23$ & $<0.17$ & $<0.17$ & $<0.18$ \\
\midrule
$H_0$ ($\mathrm{km\,s^{-1}\,Mpc^{-1}}$) & $69.82^{+0.73}_{-0.86}$ & $65.4\pm 1.8$ & $69.53^{+0.73}_{-0.85}$ & $69.84\pm 0.75$ & $65.2^{+1.6}_{-1.9}$ & $69.58^{+0.65}_{-0.76}$ \\
$r_{\rm d}$ (Mpc) & $145.4^{+1.4}_{-1.0}$ & $148.5^{+1.8}_{-1.7}$ & $145.6^{+1.4}_{-1.1}$ & $145.4^{+1.1}_{-0.91}$ & $148.6^{+1.6}_{-1.4}$ & $145.5^{+1.2}_{-0.87}$ \\
$\sigma_8$ & $0.820^{+0.011}_{-0.0097}$ & $0.797\pm 0.014$ & $0.817^{+0.012}_{-0.0094}$ & $0.8276^{+0.0082}_{-0.0066}$ & $0.803\pm 0.012$ & $0.8260^{+0.0081}_{-0.0070}$ \\
$S_8$ & $0.815^{+0.011}_{-0.0095}$ & $0.837\pm 0.014$ & $0.816^{+0.011}_{-0.0094}$ & $0.8232^{+0.0079}_{-0.0067}$ & $0.846\pm 0.011$ & $0.8246^{+0.0081}_{-0.0069}$ \\
$\Omega_{\rm m}$ & $0.2971\pm 0.0042$ & $0.332^{+0.014}_{-0.016}$ & $0.2994\pm 0.0041$ & $0.2969\pm 0.0042$ & $0.334\pm 0.015$ & $0.2990\pm 0.0039$ \\
\midrule
$\Delta\chi^2_{\min,\Lambda\mathrm{CDM}}$ & $-0.99$ & $-2.20$ & $0.52$ & $-2.59$ & $-2.28$ & $-2.07$ \\
$\Delta\ln Z_{\Lambda\mathrm{CDM}}$ & $-0.61$ & $-1.83$ & $-1.04$ & $-0.16$ & $-2.27$ & $-1.58$ \\
\bottomrule
\end{tabular}%
}
\caption{Marginalised constraints on the parameters of the flat varying-$m_e$ model for the six data combinations without H0DN. We report posterior means and $68\%$ credible intervals, or $95\%$ upper limits for one-sided constraints. For each data combination, a negative $\Delta\chi^2_{\min,\Lambda\mathrm{CDM}}$ indicates a better fit than the flat $\Lambda{\rm CDM}+\sum m_\nu$ reference model, and a positive $\Delta\ln Z_{\Lambda\mathrm{CDM}}$ indicates that the Bayesian evidence favours the extension.}
\label{tab:constraints-me-no-h0dn}
\end{table*}

\begin{table*}
\centering
\small
\setlength{\tabcolsep}{4pt}
\renewcommand{\arraystretch}{1.23}
\resizebox{\textwidth}{!}{%
\begin{tabular}{@{}lcccccc@{}}
\toprule
\textbf{Parameter} & \shortstack{\textbf{CMB}\\\textbf{+DESI}} & \shortstack{\textbf{CMB}\\\textbf{+DESDVK}} & \shortstack{\textbf{CMB}\\\textbf{+DESI+DESDVK}} & \shortstack{\textbf{SPA}\\\textbf{+DESI}} & \shortstack{\textbf{SPA}\\\textbf{+DESDVK}} & \shortstack{\textbf{SPA}\\\textbf{+DESI+DESDVK}} \\
\midrule
$\Omega_{\rm b}h^2$ & $0.02293\pm 0.00017$ & $0.02294\pm 0.00016$ & $0.02294\pm 0.00018$ & $0.02296^{+0.00014}_{-0.00016}$ & $0.02299\pm 0.00014$ & $0.02297\pm 0.00015$ \\
$\Omega_{\rm c}h^2$ & $0.1258^{+0.0020}_{-0.0023}$ & $0.1249^{+0.0020}_{-0.0024}$ & $0.1264\pm 0.0021$ & $0.1249^{+0.0017}_{-0.0019}$ & $0.1243^{+0.0016}_{-0.0019}$ & $0.1254\pm 0.0018$ \\
$100\theta_{\rm s}$ & $1.04172\pm 0.00029$ & $1.04179\pm 0.00030$ & $1.04172\pm 0.00029$ & $1.04157\pm 0.00023$ & $1.04162\pm 0.00023$ & $1.04157\pm 0.00023$ \\
$\tau_{\rm reio}$ & $0.0550^{+0.0070}_{-0.0082}$ & $0.0544\pm 0.0076$ & $0.0552^{+0.0074}_{-0.0084}$ & $0.0569\pm 0.0075$ & $0.0574\pm 0.0078$ & $0.0574^{+0.0073}_{-0.0082}$ \\
$n_{\rm s}$ & $0.9603\pm 0.0041$ & $0.9622\pm 0.0044$ & $0.9596\pm 0.0041$ & $0.9662\pm 0.0034$ & $0.9676\pm 0.0036$ & $0.9657\pm 0.0034$ \\
$\ln(10^{10}A_{\rm s})$ & $3.052\pm 0.016$ & $3.049^{+0.014}_{-0.016}$ & $3.053^{+0.015}_{-0.017}$ & $3.056^{+0.014}_{-0.015}$ & $3.056^{+0.014}_{-0.016}$ & $3.059^{+0.015}_{-0.017}$ \\
$m_e/m_{e,0}$ & $1.0316^{+0.0081}_{-0.0097}$ & $1.0301^{+0.0064}_{-0.0090}$ & $1.0336\pm 0.0090$ & $1.0268^{+0.0062}_{-0.0077}$ & $1.0273^{+0.0053}_{-0.0070}$ & $1.0281\pm 0.0071$ \\
$\sum m_\nu$ (eV) & $0.23^{+0.10}_{-0.14}$ & $<0.39$ & $0.27^{+0.11}_{-0.14}$ & $0.15^{+0.070}_{-0.11}$ & $<0.28$ & $0.19\pm 0.092$ \\
\midrule
$H_0$ ($\mathrm{km\,s^{-1}\,Mpc^{-1}}$) & $71.93\pm 0.69$ & $72.48\pm 0.76$ & $71.83\pm 0.69$ & $71.70\pm 0.61$ & $72.40\pm 0.76$ & $71.57\pm 0.62$ \\
$r_{\rm d}$ (Mpc) & $142.2^{+1.5}_{-1.3}$ & $142.6^{+1.4}_{-1.1}$ & $141.9\pm 1.4$ & $142.9^{+1.2}_{-1.1}$ & $142.9^{+1.2}_{-0.92}$ & $142.6\pm 1.2$ \\
$\sigma_8$ & $0.815^{+0.018}_{-0.014}$ & $0.825^{+0.020}_{-0.012}$ & $0.810^{+0.018}_{-0.016}$ & $0.829^{+0.012}_{-0.0097}$ & $0.836^{+0.013}_{-0.0092}$ & $0.825\pm 0.011$ \\
$S_8$ & $0.805^{+0.016}_{-0.013}$ & $0.803^{+0.014}_{-0.012}$ & $0.803^{+0.016}_{-0.014}$ & $0.8161^{+0.0097}_{-0.0083}$ & $0.8122\pm 0.0085$ & $0.8156\pm 0.0093$ \\
$\Omega_{\rm m}$ & $0.2922\pm 0.0041$ & $0.2849^{+0.0067}_{-0.0083}$ & $0.2951\pm 0.0039$ & $0.2908\pm 0.0039$ & $0.2835^{+0.0059}_{-0.0071}$ & $0.2935\pm 0.0038$ \\
\midrule
$\Delta\chi^2_{\min,\Lambda\mathrm{CDM}}$ & $-19.95$ & $-22.98$ & $-18.08$ & $-24.24$ & $-26.69$ & $-24.02$ \\
$\Delta\ln Z_{\Lambda\mathrm{CDM}}$ & $9.85$ & $10.83$ & $7.73$ & $11.46$ & $13.02$ & $9.87$ \\
\bottomrule
\end{tabular}%
}
\caption{As in Table~\ref{tab:constraints-me-no-h0dn}, with the H0DN prior on $H_0$ included in each fit.}
\label{tab:constraints-me-with-h0dn}
\end{table*}

\begin{table*}
\centering
\small
\setlength{\tabcolsep}{4pt}
\renewcommand{\arraystretch}{1.23}
\resizebox{\textwidth}{!}{%
\begin{tabular}{@{}lcccccc@{}}
\toprule
\textbf{Parameter} & \shortstack{\textbf{CMB}\\\textbf{+DESI}} & \shortstack{\textbf{CMB}\\\textbf{+DESDVK}} & \shortstack{\textbf{CMB}\\\textbf{+DESI+DESDVK}} & \shortstack{\textbf{SPA}\\\textbf{+DESI}} & \shortstack{\textbf{SPA}\\\textbf{+DESDVK}} & \shortstack{\textbf{SPA}\\\textbf{+DESI+DESDVK}} \\
\midrule
$\Omega_{\rm b}h^2$ & $0.02278^{+0.00030}_{-0.00037}$ & $0.02332^{+0.00073}_{-0.00097}$ & $0.02247^{+0.00026}_{-0.00030}$ & $0.02284^{+0.00028}_{-0.00037}$ & $0.02358\pm 0.00084$ & $0.02253^{+0.00025}_{-0.00030}$ \\
$\Omega_{\rm c}h^2$ & $0.1219^{+0.0020}_{-0.0027}$ & $0.1237^{+0.0038}_{-0.0056}$ & $0.1207^{+0.0020}_{-0.0024}$ & $0.1222^{+0.0017}_{-0.0023}$ & $0.1248\pm 0.0043$ & $0.1210^{+0.0017}_{-0.0020}$ \\
$100\theta_{\rm s}$ & $1.04190\pm 0.00029$ & $1.04198\pm 0.00031$ & $1.04186\pm 0.00029$ & $1.04167\pm 0.00024$ & $1.04176\pm 0.00024$ & $1.04164\pm 0.00023$ \\
$\tau_{\rm reio}$ & $0.0544\pm 0.0076$ & $0.0504^{+0.0081}_{-0.0072}$ & $0.0551\pm 0.0076$ & $0.0563^{+0.0066}_{-0.0075}$ & $0.0517\pm 0.0082$ & $0.0578\pm 0.0076$ \\
$n_{\rm s}$ & $0.9657\pm 0.0042$ & $0.9682\pm 0.0048$ & $0.9646\pm 0.0042$ & $0.9699\pm 0.0035$ & $0.9727\pm 0.0041$ & $0.9687\pm 0.0035$ \\
$\ln(10^{10}A_{\rm s})$ & $3.045\pm 0.015$ & $3.034\pm 0.017$ & $3.046\pm 0.015$ & $3.051^{+0.012}_{-0.014}$ & $3.037\pm 0.017$ & $3.054\pm 0.014$ \\
$m_e/m_{e,0}$ & $1.018^{+0.012}_{-0.017}$ & $1.040^{+0.031}_{-0.044}$ & $1.005^{+0.011}_{-0.014}$ & $1.020^{+0.012}_{-0.016}$ & $1.050\pm 0.036$ & $1.0064^{+0.0099}_{-0.013}$ \\
$\Omega_k$ & $-0.0013\pm 0.0029$ & $-0.0157^{+0.011}_{-0.0097}$ & $0.0015\pm 0.0025$ & $-0.0017\pm 0.0028$ & $-0.019^{+0.011}_{-0.010}$ & $0.0011\pm 0.0026$ \\
$\sum m_\nu$ (eV) & $<0.25$ & $<0.73$ & $<0.21$ & $<0.21$ & $<0.68$ & $<0.16$ \\
\midrule
$H_0$ ($\mathrm{km\,s^{-1}\,Mpc^{-1}}$) & $70.4^{+1.2}_{-1.5}$ & $66.8^{+2.1}_{-2.4}$ & $69.0^{+1.1}_{-1.3}$ & $70.6^{+1.2}_{-1.5}$ & $67.0\pm 2.1$ & $69.2^{+1.0}_{-1.2}$ \\
$r_{\rm d}$ (Mpc) & $144.6^{+2.4}_{-1.8}$ & $141.8^{+5.9}_{-4.5}$ & $146.4^{+2.0}_{-1.7}$ & $144.3^{+2.2}_{-1.7}$ & $140.4\pm 4.9$ & $146.1^{+1.9}_{-1.5}$ \\
$\sigma_8$ & $0.822^{+0.012}_{-0.011}$ & $0.782^{+0.025}_{-0.019}$ & $0.816\pm 0.011$ & $0.8299\pm 0.0089$ & $0.783\pm 0.018$ & $0.8247\pm 0.0084$ \\
$S_8$ & $0.814^{+0.012}_{-0.0097}$ & $0.829^{+0.023}_{-0.017}$ & $0.818^{+0.011}_{-0.0096}$ & $0.820^{+0.010}_{-0.0080}$ & $0.832\pm 0.015$ & $0.8264^{+0.0085}_{-0.0075}$ \\
$\Omega_{\rm m}$ & $0.2943\pm 0.0073$ & $0.337\pm 0.016$ & $0.3021\pm 0.0065$ & $0.2932\pm 0.0073$ & $0.339\pm 0.015$ & $0.3014\pm 0.0066$ \\
\midrule
$\Delta\chi^2_{\min,\Lambda\mathrm{CDM}}$ & $0.68$ & $-1.20$ & $-1.05$ & $-2.18$ & $-3.36$ & $-2.87$ \\
$\Delta\ln Z_{\Lambda\mathrm{CDM}}$ & $-4.58$ & $-2.43$ & $-5.41$ & $-5.24$ & $-3.54$ & $-6.10$ \\
\bottomrule
\end{tabular}%
}
\caption{As in Table~\ref{tab:constraints-me-no-h0dn}, for the $m_e+\Omega_k$ model with both the electron mass at recombination and spatial curvature free. All fits exclude H0DN.}
\label{tab:constraints-me-omegak-no-h0dn}
\end{table*}

\begin{table*}
\centering
\small
\setlength{\tabcolsep}{4pt}
\renewcommand{\arraystretch}{1.23}
\resizebox{\textwidth}{!}{%
\begin{tabular}{@{}lcccccc@{}}
\toprule
\textbf{Parameter} & \shortstack{\textbf{CMB}\\\textbf{+DESI}} & \shortstack{\textbf{CMB}\\\textbf{+DESDVK}} & \shortstack{\textbf{CMB}\\\textbf{+DESI+DESDVK}} & \shortstack{\textbf{SPA}\\\textbf{+DESI}} & \shortstack{\textbf{SPA}\\\textbf{+DESDVK}} & \shortstack{\textbf{SPA}\\\textbf{+DESI+DESDVK}} \\
\midrule
$\Omega_{\rm b}h^2$ & $0.02333\pm 0.00023$ & $0.02487^{+0.00063}_{-0.00057}$ & $0.02320\pm 0.00023$ & $0.02336\pm 0.00021$ & $0.02506^{+0.00058}_{-0.00046}$ & $0.02326\pm 0.00021$ \\
$\Omega_{\rm c}h^2$ & $0.1256^{+0.0020}_{-0.0022}$ & $0.1332^{+0.0035}_{-0.0028}$ & $0.1264\pm 0.0021$ & $0.1252^{+0.0017}_{-0.0019}$ & $0.1330^{+0.0027}_{-0.0024}$ & $0.1256^{+0.0017}_{-0.0019}$ \\
$100\theta_{\rm s}$ & $1.04189\pm 0.00029$ & $1.04205\pm 0.00031$ & $1.04182^{+0.00027}_{-0.00031}$ & $1.04169\pm 0.00024$ & $1.04183\pm 0.00024$ & $1.04167\pm 0.00023$ \\
$\tau_{\rm reio}$ & $0.0536\pm 0.0078$ & $0.0504\pm 0.0084$ & $0.0543^{+0.0073}_{-0.0082}$ & $0.0554\pm 0.0079$ & $0.0509^{+0.0087}_{-0.0073}$ & $0.0565\pm 0.0077$ \\
$n_{\rm s}$ & $0.9654\pm 0.0045$ & $0.9671\pm 0.0050$ & $0.9626\pm 0.0043$ & $0.9701\pm 0.0036$ & $0.9735\pm 0.0040$ & $0.9683\pm 0.0036$ \\
$\ln(10^{10}A_{\rm s})$ & $3.045\pm 0.016$ & $3.037\pm 0.017$ & $3.049\pm 0.016$ & $3.050\pm 0.016$ & $3.036^{+0.018}_{-0.015}$ & $3.054^{+0.014}_{-0.016}$ \\
$m_e/m_{e,0}$ & $1.0439^{+0.0090}_{-0.010}$ & $1.113^{+0.027}_{-0.023}$ & $1.0422\pm 0.0099$ & $1.0423\pm 0.0090$ & $1.116^{+0.024}_{-0.020}$ & $1.0395\pm 0.0091$ \\
$\Omega_k$ & $-0.0051\pm 0.0019$ & $-0.0257\pm 0.0080$ & $-0.0035\pm 0.0020$ & $-0.0052\pm 0.0018$ & $-0.0283^{+0.0065}_{-0.0077}$ & $-0.0039\pm 0.0018$ \\
$\sum m_\nu$ (eV) & $0.19^{+0.083}_{-0.14}$ & $0.70\pm 0.23$ & $0.25^{+0.10}_{-0.13}$ & $0.16^{+0.077}_{-0.11}$ & $0.63^{+0.16}_{-0.14}$ & $0.19\pm 0.091$ \\
\midrule
$H_0$ ($\mathrm{km\,s^{-1}\,Mpc^{-1}}$) & $72.88\pm 0.76$ & $72.86\pm 0.77$ & $72.46\pm 0.75$ & $72.82\pm 0.76$ & $72.81\pm 0.76$ & $72.37\pm 0.73$ \\
$r_{\rm d}$ (Mpc) & $140.9\pm 1.4$ & $132.1^{+2.6}_{-3.4}$ & $140.9\pm 1.4$ & $141.1\pm 1.3$ & $131.8^{+2.2}_{-2.9}$ & $141.3\pm 1.3$ \\
$\sigma_8$ & $0.826^{+0.017}_{-0.013}$ & $0.771\pm 0.026$ & $0.816^{+0.018}_{-0.015}$ & $0.834^{+0.012}_{-0.0099}$ & $0.785^{+0.014}_{-0.018}$ & $0.828\pm 0.011$ \\
$S_8$ & $0.803^{+0.014}_{-0.011}$ & $0.786\pm 0.017$ & $0.803^{+0.015}_{-0.013}$ & $0.8105\pm 0.0091$ & $0.7990\pm 0.0098$ & $0.8118\pm 0.0091$ \\
$\Omega_{\rm m}$ & $0.2842\pm 0.0049$ & $0.312\pm 0.011$ & $0.2900\pm 0.0048$ & $0.2834\pm 0.0046$ & $0.3109\pm 0.0094$ & $0.2881\pm 0.0045$ \\
\midrule
$\Delta\chi^2_{\min,\Lambda\mathrm{CDM}}$ & $-25.28$ & $-31.82$ & $-22.23$ & $-32.22$ & $-39.73$ & $-27.59$ \\
$\Delta\ln Z_{\Lambda\mathrm{CDM}}$ & $7.71$ & $13.54$ & $6.99$ & $10.20$ & $14.85$ & $7.94$ \\
\bottomrule
\end{tabular}%
}
\caption{As in Table~\ref{tab:constraints-me-no-h0dn}, for the $m_e+\Omega_k$ model with the H0DN prior on $H_0$ included in each fit.}
\label{tab:constraints-me-omegak-with-h0dn}
\end{table*}

\begin{table*}
\centering
\small
\setlength{\tabcolsep}{9pt}
\renewcommand{\arraystretch}{1.11}
\begin{tabular}{@{}lccc@{}}
\toprule
Data & H0DN & $\sum m_\nu$ (68\% CL) & $\sum m_\nu$ (95\% CL) \\
\midrule
\multicolumn{4}{@{}l}{\textbf{\boldmath$\Lambda{\rm CDM}+\sum m_\nu$}} \\
CMB+DESI & $-$ & $<0.034$ & $<0.072$ \\
CMB+DESI & $+$ & $<0.022$ & $<0.050$ \\
CMB+DESDVK & $-$ & $0.11^{+0.028}_{-0.10}$ & $<0.24$ \\
CMB+DESDVK & $+$ & $<0.022$ & $<0.052$ \\
CMB+DESI+DESDVK & $-$ & $<0.037$ & $<0.079$ \\
CMB+DESI+DESDVK & $+$ & $<0.023$ & $<0.053$ \\
SPA+DESI & $-$ & $<0.025$ & $<0.056$ \\
SPA+DESI & $+$ & $<0.016$ & $<0.037$ \\
SPA+DESDVK & $-$ & $<0.11$ & $<0.20$ \\
SPA+DESDVK & $+$ & $<0.019$ & $<0.044$ \\
SPA+DESI+DESDVK & $-$ & $<0.029$ & $<0.060$ \\
SPA+DESI+DESDVK & $+$ & $<0.019$ & $<0.043$ \\
\midrule
\multicolumn{4}{@{}l}{\textbf{varying $m_e$}} \\
CMB+DESI & $-$ & $<0.097$ & $<0.22$ \\
CMB+DESI & $+$ & $0.23^{+0.10}_{-0.14}$ & $<0.44$ \\
CMB+DESDVK & $-$ & $<0.094$ & $<0.21$ \\
CMB+DESDVK & $+$ & $<0.21$ & $<0.39$ \\
CMB+DESI+DESDVK & $-$ & $<0.10$ & $<0.23$ \\
CMB+DESI+DESDVK & $+$ & $0.27^{+0.11}_{-0.14}$ & $0.27^{+0.24}_{-0.24}$ \\
SPA+DESI & $-$ & $<0.077$ & $<0.17$ \\
SPA+DESI & $+$ & $0.15^{+0.070}_{-0.11}$ & $<0.31$ \\
SPA+DESDVK & $-$ & $<0.077$ & $<0.17$ \\
SPA+DESDVK & $+$ & $<0.15$ & $<0.28$ \\
SPA+DESI+DESDVK & $-$ & $<0.083$ & $<0.18$ \\
SPA+DESI+DESDVK & $+$ & $0.19\pm 0.092$ & $<0.34$ \\
\midrule
\multicolumn{4}{@{}l}{\textbf{$m_e+\Omega_k$}} \\
CMB+DESI & $-$ & $<0.11$ & $<0.25$ \\
CMB+DESI & $+$ & $0.19^{+0.083}_{-0.14}$ & $<0.39$ \\
CMB+DESDVK & $-$ & $<0.40$ & $<0.73$ \\
CMB+DESDVK & $+$ & $0.70\pm 0.23$ & $0.70^{+0.46}_{-0.45}$ \\
CMB+DESI+DESDVK & $-$ & $<0.090$ & $<0.21$ \\
CMB+DESI+DESDVK & $+$ & $0.25^{+0.10}_{-0.13}$ & $0.25^{+0.22}_{-0.23}$ \\
SPA+DESI & $-$ & $<0.096$ & $<0.21$ \\
SPA+DESI & $+$ & $0.16^{+0.077}_{-0.11}$ & $<0.31$ \\
SPA+DESDVK & $-$ & $<0.45$ & $<0.68$ \\
SPA+DESDVK & $+$ & $0.63^{+0.16}_{-0.14}$ & $0.63^{+0.28}_{-0.33}$ \\
SPA+DESI+DESDVK & $-$ & $<0.074$ & $<0.16$ \\
SPA+DESI+DESDVK & $+$ & $0.19\pm 0.091$ & $<0.34$ \\
\bottomrule
\end{tabular}
\caption{Marginalised constraints on the sum of neutrino masses, $\sum m_\nu$, in eV. We report $68\%$ and $95\%$ credible intervals or upper limits. The $-$ and $+$ signs denote fits without and with the H0DN prior on $H_0$, respectively.}
\label{tab:mass-constraints}
\end{table*}

\begin{figure*}
\centering
\includegraphics[width=\textwidth,height=0.90\textheight,keepaspectratio]{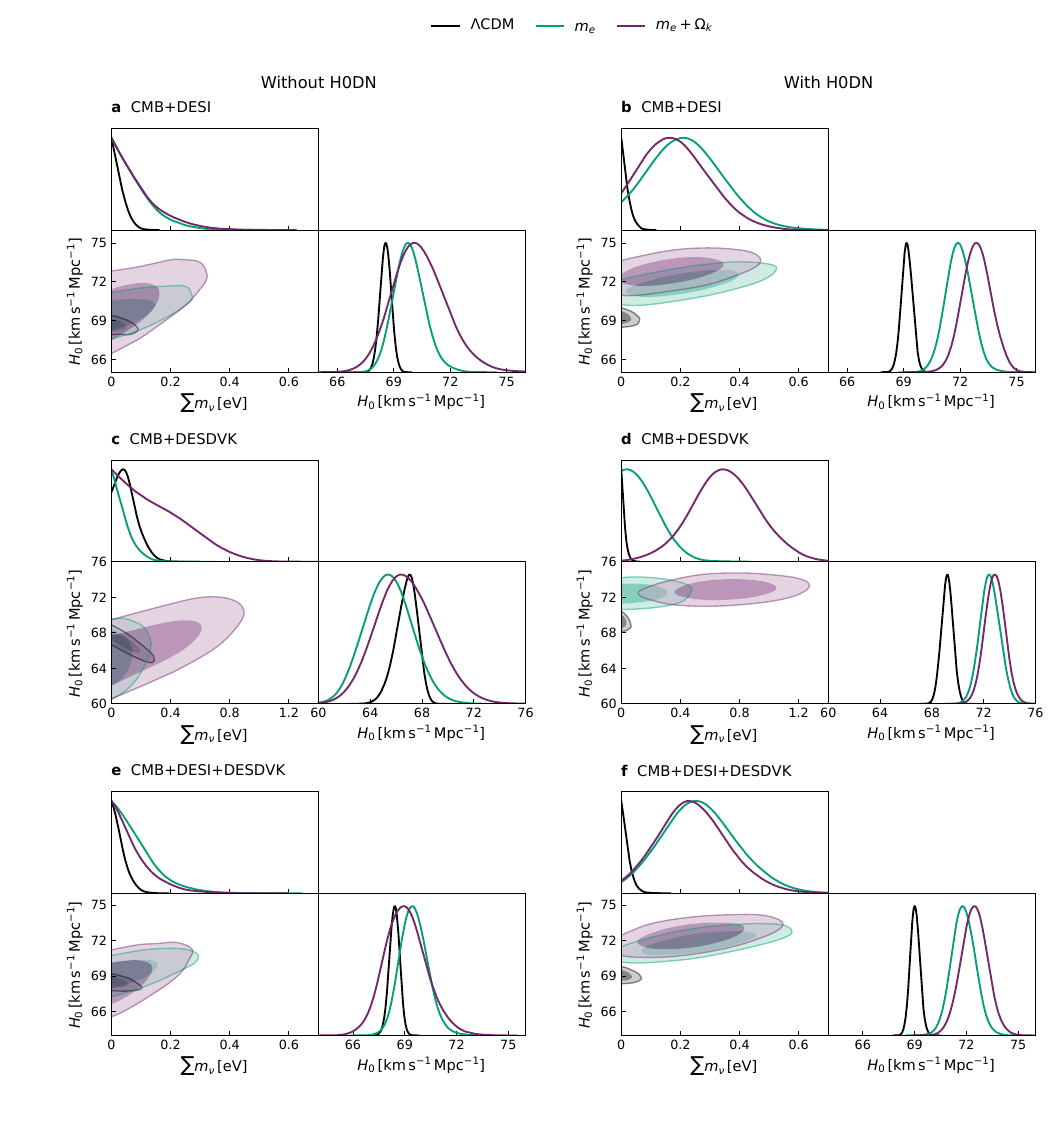}
\\
\caption{Marginalised posteriors for $\sum m_\nu$ and $H_0$ in the flat $\Lambda{\rm CDM}+\sum m_\nu$, flat varying-$m_e$, and $m_e+\Omega_k$ models. From top to bottom, the rows show the Planck-based CMB combination with DESI, DESDVK, and DESI+DESDVK. The left and right columns show fits without and with the H0DN prior on $H_0$, respectively. The 1D posteriors on the diagonal are normalised to unit peak, and the 2D contours enclose $68\%$ and $95\%$ of the joint posterior probability.}
\label{fig:mass-h0-cmb}
\end{figure*}

\begin{figure*}
\centering
\includegraphics[width=\textwidth,height=0.90\textheight,keepaspectratio]{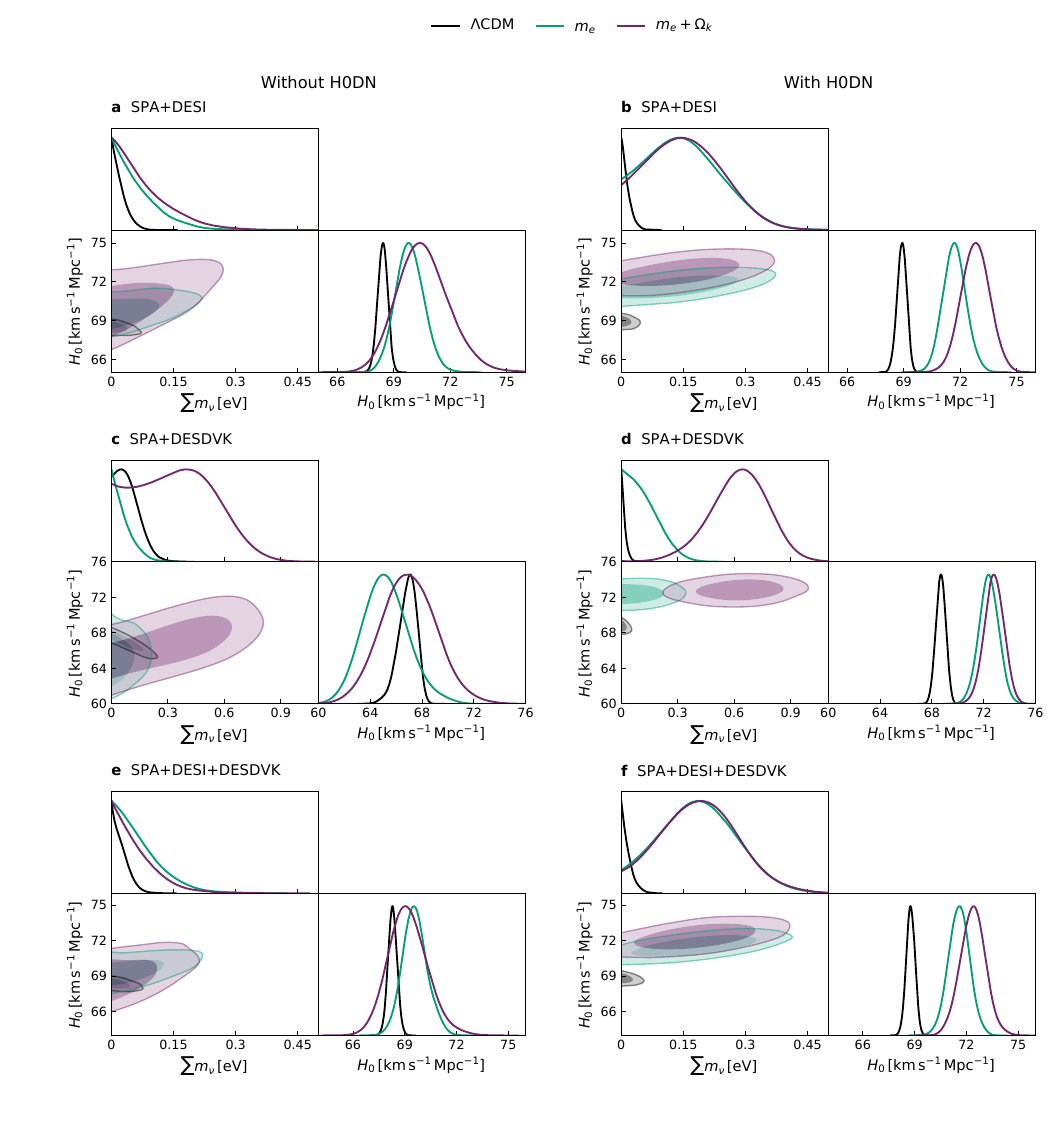}
\\
\caption{Marginalised posteriors for $\sum m_\nu$ and $H_0$ in the flat $\Lambda{\rm CDM}+\sum m_\nu$, flat varying-$m_e$, and $m_e+\Omega_k$ models. From top to bottom, the rows show the SPA combination with DESI, DESDVK, and DESI+DESDVK. The left and right columns show fits without and with the H0DN prior on $H_0$, respectively. The 1D posteriors on the diagonal are normalised to unit peak, and the 2D contours enclose $68\%$ and $95\%$ of the joint posterior probability.}
\label{fig:mass-h0-spa}
\end{figure*}

\begin{figure*}
\centering
\includegraphics[width=\textwidth]{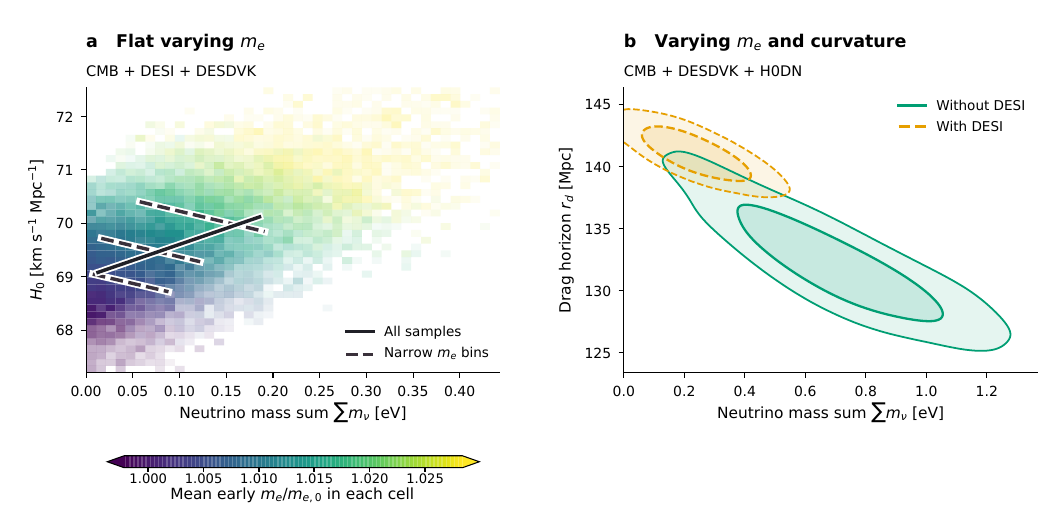}
\\
\caption{\textit{Left panel (a).} Joint posterior of $H_0$ and $\sum m_\nu$ in the flat varying-$m_e$ model for CMB+DESI+DESDVK without H0DN. In each cell, the colour gives the posterior-weighted mean of $m_e/m_{e,0}$, and the opacity increases with the total posterior weight. The weighted linear fit to the full sample (solid line) has a positive slope, while the fits within the 15th--25th, 45th--55th, and 75th--85th percentile ranges of $m_e/m_{e,0}$ (dashed lines) each have a negative slope. \textit{Right panel (b).} The $68\%$ and $95\%$ credible contours in the $r_d$--$\sum m_\nu$ plane for the $m_e+\Omega_k$ model, shown for CMB+DESDVK+H0DN (solid green) and CMB+DESI+DESDVK+H0DN (dashed orange). Adding DESI shifts the contours towards longer drag horizons and smaller neutrino masses.}
\label{fig:neutrino-geometry}
\end{figure*}

\begin{figure*}
\centering
\includegraphics[width=\textwidth]{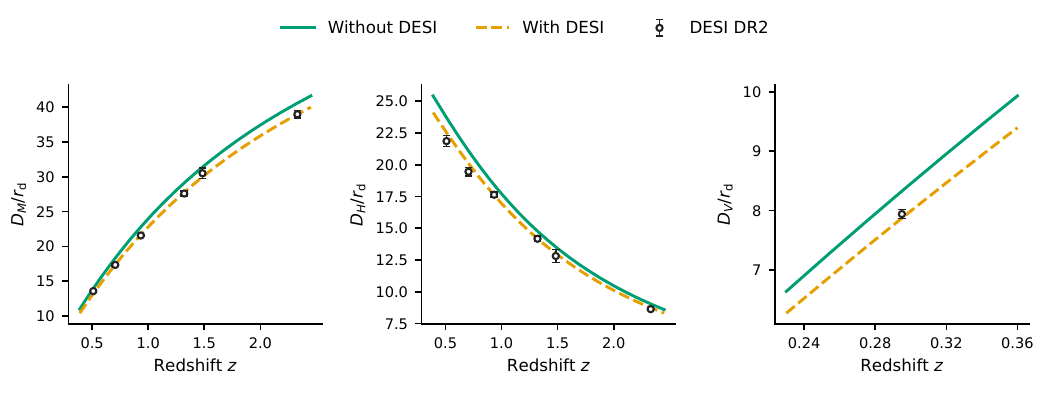}
\\
\caption{DESI DR2 BAO distance measurements with $1\sigma$ uncertainties. The curves show the best-fit predictions of the $m_e+\Omega_k$ model for CMB+DESDVK+H0DN before and after including DESI.}
\label{fig:bao-bestfit}
\end{figure*}

\section{Results}
\label{sec:results}

We report the marginalised parameter constraints for the 36 fits in Tables~\ref{tab:constraints-lcdm-no-h0dn}--\ref{tab:constraints-me-omegak-with-h0dn}, where each pair of tables gives the results for one cosmological model before and after imposing the H0DN prior. Within each table, the columns show how the constraints change when the Planck-based CMB likelihood or SPA is combined with DESI BAO, DESDVK supernovae, or both. Table~\ref{tab:mass-constraints} collects the corresponding $68\%$ and $95\%$ credible intervals or upper limits on $\sum m_\nu$, while the tables for the two extensions also report the change in the minimum sampled $\chi^2$ and in the Bayesian evidence relative to the flat $\Lambda{\rm CDM}+\sum m_\nu$ fit to the same data. For CMB+DESI+DESDVK without H0DN, the conventional fixed mass fit with one $0.06\,\mathrm{eV}$ massive neutrino gives $H_0=68.27\pm0.28\,\mathrm{km\,s^{-1}\,Mpc^{-1}}$. The reference fit with three degenerate species and free $\sum m_\nu$ gives $H_0=68.40\pm0.30\,\mathrm{km\,s^{-1}\,Mpc^{-1}}$ (Table~\ref{tab:constraints-lcdm-no-h0dn}).

Figures~\ref{fig:mass-h0-cmb} and~\ref{fig:mass-h0-spa} show how these mass constraints arise from the joint posterior of $H_0$ and $\sum m_\nu$ for the Planck-based combination and SPA, respectively. The rows correspond to DESI, DESDVK, and their combination, while the left and right columns give the fits without and with H0DN. The contours enclose $68\%$ and $95\%$ of the joint posterior probability, and the one-dimensional distributions are normalised to unit peak so that their shapes can be compared across models. A difference between the models is already apparent in the left-hand panels, before the local measurement enters the analysis. In flat $\Lambda{\rm CDM}+\sum m_\nu$, the contours follow the familiar anticorrelation along which a higher $H_0$ favours a smaller neutrino mass. Allowing the electron mass at recombination to vary reverses this correlation, so that higher $H_0$ and larger $\sum m_\nu$ are favoured together even in flat geometry. The reversal persists when spatial curvature is also free. The full triangle plots, including the correlations with $m_e/m_{e,0}$ and $\Omega_k$, are given in Appendix~\ref{app:posteriors}.

The origin of the reversal can be seen in Fig.~\ref{fig:neutrino-geometry}a for the flat varying-$m_e$ fit to CMB+DESI+DESDVK without H0DN. The colour of each cell indicates its mean $m_e/m_{e,0}$, while the opacity increases with its posterior weight. Although the fit to the full sample has a positive slope, shown by the solid line, the three dashed lines fitted within narrow percentile intervals in the lower, middle, and upper parts of the $m_e/m_{e,0}$ posterior all have negative slopes. Thus, at approximately fixed $m_e$, increasing the neutrino mass still favours a lower $H_0$. What changes as we move across the intervals is that a larger electron mass shifts the preferred region towards both higher $H_0$ and larger $\sum m_\nu$. It is this displacement that produces the positive correlation after marginalisation over $m_e$ and accounts for the common direction of variation identified by \citet{Schoneberg:2026vaf}.

To understand why a larger electron mass can accommodate a larger neutrino mass, it is useful to follow the baryon and cold dark matter densities from recombination to the present. Across the 36 fits, the combinations $\omega_b/(m_e/m_{e,0})$, $\omega_c/(m_e/m_{e,0})$, and $r_d(m_e/m_{e,0})$ are nearly constant. As $m_e$ increases, the CMB therefore favours larger physical densities $\omega_b$ and $\omega_c$ and a shorter sound horizon at baryon drag, $r_d$. Since DESI tightly constrains $r_d h$, a shorter $r_d$ is accompanied by a larger $h$, approximately in proportion to $m_e/m_{e,0}$. The present baryon and cold dark matter fraction then scales as
\begin{equation}
  \Omega_{cb}=\frac{\omega_b+\omega_c}{h^2}
  \ \propto\ \frac{m_e/m_{e,0}}{h^2}.
\end{equation}
Although the physical densities increase, $h^2$ grows faster, so baryons and cold dark matter account for a smaller fraction of the present critical density. At a given total matter fraction $\Omega_m$ inferred from late-time distances, this leaves room for a larger neutrino contribution, $\Omega_\nu=\Omega_m-\Omega_{cb}$. For the mass sums favoured here, neutrinos are predominantly relativistic at recombination but contribute to the matter density today, allowing the late-time matter budget to change while the early-time acoustic scalings remain approximately preserved.

The distinction between $\Omega_m$ and $\Omega_{cb}$ is particularly relevant when comparing BAO and supernovae. DESI measures distances in units of $r_d$ and constrains both $r_d h$ and the redshift dependence of the expansion, whereas DESDVK marginalises over the absolute supernova magnitude and constrains $\Omega_m$ through the shape of the luminosity-distance relation. DESDVK favours a higher $\Omega_m$ than DESI, but the implications for neutrino mass depend on how much of that increase can be supplied by baryons and cold dark matter. In the absence of H0DN, the supernova fit can move towards a lower $h$, thereby increasing $\Omega_{cb}$ even if the physical densities change very little.

In flat $\Lambda{\rm CDM}+\sum m_\nu$, where the CMB directly constrains $\omega_b$ and $\omega_c$, the lower matter fraction preferred by DESI leaves little room for a neutrino contribution. For both CMB+DESI and SPA+DESI, the central values of $\Omega_m$ and $\Omega_{cb}$ differ by less than $0.001$, consistent with the tight $95\%$ upper limits of $\sum m_\nu<0.072\,{\rm eV}$ and $<0.056\,{\rm eV}$, respectively. Replacing DESI with DESDVK favours a higher $\Omega_m$ and a lower $H_0$. The lower $h$ raises $\Omega_{cb}=(\omega_b+\omega_c)/h^2$, accounting for part of the increase in $\Omega_m$. The difference between the central values nevertheless grows to approximately $0.002$--$0.003$, leaving room for a larger neutrino contribution. This shift is visible in panel~(c) of Figs.~\ref{fig:mass-h0-cmb} and~\ref{fig:mass-h0-spa}, where the mass posteriors peak near $0.08\,{\rm eV}$ for CMB+DESDVK and $0.06\,{\rm eV}$ for SPA+DESDVK, respectively.

In the flat varying-$m_e$ model, the CMB approximately preserves $r_s H_0\sqrt{\Omega_m}$ along its geometric degeneracy, where $r_s$ is the sound horizon at recombination. Relative to DESI, the fit with DESDVK accommodates the higher $\Omega_m$ with a lower $H_0$ and a longer sound horizon (Table~\ref{tab:constraints-me-no-h0dn}). The decrease in $h^2$ raises $\Omega_{cb}$ sufficiently to account for most of the increase in $\Omega_m$, explaining why the two probes select different expansion histories yet yield similar neutrino-mass bounds. The Planck-based $95\%$ upper limits are $0.22\,{\rm eV}$ with DESI and $0.21\,{\rm eV}$ with DESDVK, while SPA gives $0.17\,{\rm eV}$ in both cases. Allowing $m_e$ to vary therefore changes the interpretation of the DESI constraint in particular. Even with flatness imposed and using cosmological data alone, the mass bounds accommodate the minimum sums required by oscillation measurements for both normal and inverted ordering, approximately $0.06$ and $0.10\,{\rm eV}$, respectively~\citep{Esteban:2024eli}.

Before imposing H0DN, we compare the $H_0$ inferred from each cosmological fit with the independent local measurement of $73.50\pm0.81\,\mathrm{km\,s^{-1}\,Mpc^{-1}}$. We combine the independent uncertainties in quadrature, using the cosmological uncertainty towards H0DN, and adopt a discrepancy below $3\sigma$ as our criterion for combining the measurements. None of the six data combinations in flat $\Lambda{\rm CDM}+\sum m_\nu$ or in the flat varying-$m_e$ model meets this criterion (Tables~\ref{tab:constraints-lcdm-no-h0dn} and~\ref{tab:constraints-me-no-h0dn}). When curvature is also free, the discrepancy falls to $2.14\sigma$ for CMB+DESI and $2.00\sigma$ for SPA+DESI. With supernovae as the only late-time probe, the broader cosmological uncertainties give discrepancies of $2.98\sigma$ for CMB+DESDVK and $2.89\sigma$ for SPA+DESDVK, with the former lying at the threshold to the precision of Table~\ref{tab:constraints-me-omegak-no-h0dn}. Combining BAO and supernovae tightens the cosmological constraint and gives discrepancies of $3.29\sigma$ for CMB+DESI+DESDVK and $3.34\sigma$ for SPA+DESI+DESDVK. We therefore retain the H0DN fits for combinations above the threshold solely for comparison, to show how imposing the same local prior shifts the inferred neutrino mass.

Once H0DN is imposed, the prior pulls $H_0$ upwards in all three models, with a corresponding decrease in $\Omega_m$. What differs is how the neutrino mass responds to that imposed shift. In the reference model, the local prior selects the low-mass end of the $H_0$--$\sum m_\nu$ anticorrelation. For CMB+DESI+DESDVK the $95\%$ upper limit consequently tightens from $0.079$ to $0.053\,{\rm eV}$, and for SPA+DESI+DESDVK it tightens from $0.060$ to $0.043\,{\rm eV}$ (Table~\ref{tab:mass-constraints}). Both joint limits fall below the minimum for normal ordering, illustrating how combining discrepant $H_0$ measurements in the reference model sharpens the disagreement with oscillation data.

In the varying-$m_e$ extensions, the higher $H_0$ imposed by H0DN favours a larger electron mass at recombination and a shorter $r_d$. Along this direction, $\Omega_{cb}$ decreases faster than $\Omega_m$, so the neutrino contribution can grow even as the total matter fraction falls. This also explains why supernovae have a different effect once the local prior is included. Without H0DN, much of the higher $\Omega_m$ preferred by DESDVK can be accommodated by lowering $h$ and thereby increasing $\Omega_{cb}$. When H0DN restricts this freedom, adding DESDVK to DESI favours a larger $\Omega_\nu$ and shifts the neutrino-mass posterior towards larger values.

When H0DN is imposed on CMB+DESI+DESDVK, the curved model gives $m_e/m_{e,0}=1.0422\pm0.0099$ and $\sum m_\nu=0.25^{+0.10}_{-0.13}\,{\rm eV}$ (Table~\ref{tab:constraints-me-omegak-with-h0dn}). The same fit thus favours an electron mass at recombination about $4\%$ above its present laboratory value and a neutrino mass sum that is nonzero at $95\%$ credibility. These constraints are conditional on the local prior, since the full cosmological combination in the curved model differs from H0DN by approximately $3.3\sigma$ before the prior is imposed.

For the Planck-based combination, the mass posteriors peak near $0.24\,{\rm eV}$ in both extensions. The $95\%$ credible intervals are approximately $[0.03,0.51]\,{\rm eV}$ in flat geometry and $[0.02,0.47]\,{\rm eV}$ with curvature free. Both exclude zero and accommodate mass sums consistent with either neutrino ordering, even though no oscillation lower bound is imposed. For SPA, the posteriors also peak at a positive mass, near $0.19\,{\rm eV}$ in both extensions, but each gives a $95\%$ upper limit of $0.34\,{\rm eV}$ (Table~\ref{tab:mass-constraints}). A mass sum near $0.2\,{\rm eV}$ can be tested independently through its suppression of matter clustering, while small-scale CMB polarisation probes the change in recombination history associated with a larger $m_e$.

The role of curvature can be isolated by considering CMB+DESDVK+H0DN without BAO. With the same local prior imposed, the flat and curved fits give similar expansion rates, $H_0=72.48\pm0.76$ and $72.86\pm0.77\,\mathrm{km\,s^{-1}\,Mpc^{-1}}$, respectively, yet their neutrino-mass posteriors differ substantially. As panel~(d) of Fig.~\ref{fig:mass-h0-cmb} shows, the flat posterior peaks near zero, whereas the curved fit gives $\sum m_\nu=0.70\pm0.23\,{\rm eV}$, with a $95\%$ credible interval of approximately $[0.25,1.16]\,{\rm eV}$ (Table~\ref{tab:mass-constraints}). The preference for a nonzero mass at more than $2\sigma$ in the curved fit therefore arises even though the local prior selects nearly the same $H_0$ in both geometries.

The difference can be traced to the sound horizon allowed by the CMB acoustic angle at that expansion rate. In flat geometry, $m_e/m_{e,0}$ remains close to $1.030$, and the central values $\Omega_m\simeq0.285$ and $\Omega_{cb}\simeq0.281$ illustrate that baryons and cold dark matter already account for nearly all of the inferred matter density. In a closed geometry, the transverse comoving distance to last scattering is smaller at a given radial distance, allowing a shorter $r_s$ to subtend the same acoustic angle. The curved fit can therefore accommodate a larger change in the electron mass, favouring $m_e/m_{e,0}=1.113^{+0.027}_{-0.023}$ together with $\Omega_k=-0.0257\pm0.0080$ (Table~\ref{tab:constraints-me-omegak-with-h0dn} and Fig.~\ref{fig:triangle-models-cmb-desdvk-with-h0dn}). Relative to the curved CMB+DESDVK fit without H0DN, imposing the local prior raises $\omega_b$ and $\omega_c$ by about $7\%$, whereas $h^2$ rises by about $19\%$. This difference accounts for the fall in the central value of $\Omega_{cb}$ from approximately $0.329$ to $0.298$. With $\Omega_m=0.312\pm0.011$, the resulting matter budget has $\Omega_\nu\simeq0.014$, explaining how the curved fit accommodates the much larger neutrino mass. Curvature thus determines how far the preferred mass can rise in the absence of BAO, while the correlation reversal itself is already present in flat geometry.

DESI provides a direct test of this interpretation because the curved CMB+DESDVK+H0DN fit predicts BAO distances that were not used to obtain it. Figure~\ref{fig:bao-bestfit} compares those predictions with the DESI DR2 measurements and their $1\sigma$ uncertainties, together with the best fit after DESI is included. The curved supernova fits without BAO give central values of $r_d h$ between approximately $94$ and $96\,{\rm Mpc}$, whereas the fits including DESI span $100.7$--$102.7\,{\rm Mpc}$. Since the H0DN prior already restricts $h$, the Planck-based fit responds to DESI mainly by increasing the sound horizon at baryon drag from $r_d=132.1^{+2.6}_{-3.4}\,{\rm Mpc}$ to $140.9\pm1.4\,{\rm Mpc}$. The fit then requires less curvature, with $\Omega_k$ moving to $-0.0035\pm0.0020$, and the inferred mass falls to $\sum m_\nu=0.25^{+0.10}_{-0.13}\,{\rm eV}$. These shifts can be followed together in Fig.~\ref{fig:neutrino-geometry}b, where adding BAO restricts the region with the shortest $r_d$ and the largest neutrino masses while retaining the positive mass peak.

The sensitivity of the neutrino-mass bound to BAO was also found by \citet{Schoneberg:2026vaf} in the flat varying-$m_e$ model, where removing BAO relaxed the $95\%$ upper limit from $0.123$ to $0.291\,{\rm eV}$. In our curved fits, the freedom to shorten the sound horizon further in the absence of BAO also has a consequence for structure growth. Since massive neutrinos suppress clustering below their free-streaming scale, the high-mass region of the posterior extends towards lower $\sigma_8$. The curved fits that allow the largest neutrino masses consequently give the lowest $S_8$ values in our analysis, $0.786\pm0.017$ for CMB+DESDVK+H0DN and $0.7990\pm0.0098$ for SPA+DESDVK+H0DN (Table~\ref{tab:constraints-me-omegak-with-h0dn}).

Finally, we examine how imposing H0DN changes the Bayesian evidence for the two extensions relative to the flat $\Lambda{\rm CDM}+\sum m_\nu$ reference model. For CMB+DESI+DESDVK, the evidence weakly favours the reference model over the flat varying-$m_e$ extension ($\Delta\ln Z=-1.04$), with a larger evidence difference when curvature is also free ($\Delta\ln Z=-5.41$). Imposing H0DN reverses both comparisons, giving $\Delta\ln Z=7.73$ and $6.99$, respectively. The same pattern holds for SPA+DESI+DESDVK, where the corresponding log Bayes factors change from $-1.58$ and $-6.10$ without H0DN to $9.87$ and $7.94$ with it. The positive $H_0$--$\sum m_\nu$ correlation is already present before H0DN is imposed. Including the local prior changes the relative model support because the varying-$m_e$ extensions can accommodate a higher $H_0$ together with a larger neutrino mass. Given the residual discrepancy with H0DN for the full cosmological combination, the positive log Bayes factors quantify the preference for the extensions conditional on including that prior.

The dependence of the neutrino-mass constraint on $m_e$ raises a broader question about what drives the DESI indications. BAO measure distances in units of the sound horizon at baryon drag, $r_d$, so their cosmological interpretation depends on both the late-time expansion history and the calibration of $r_d$ from the CMB. This may help explain why the same distance measurements, combined with other probes under different assumptions, have led to indications of evolving dark energy, a negative effective neutrino mass, or nonzero spatial curvature. In the models studied here, a larger electron mass at recombination shortens $r_d$, allowing the observed BAO distances to be reproduced at a higher $H_0$ while retaining a cosmological constant. Along this direction, $\Omega_{cb}$ falls, leaving room for a positive neutrino contribution to the matter density inferred from late-time distances.

In the Chevallier--Polarski--Linder (CPL) parametrization, varying $w_0$ and $w_a$ changes the redshift dependence of the BAO distances and can reduce the need for earlier recombination in the {\tt ModRec} framework~\citep{Reeves:2026nro}. For CMB, DESI DR2 and Pantheon+, adding CPL to the flat varying-$m_e$ model with free $\sum m_\nu$ lowered $H_0$ from $69.1$ to $67.6\,\mathrm{km\,s^{-1}\,Mpc^{-1}}$ and relaxed the $95\%$ upper limit on $\sum m_\nu$ from $0.123$ to $0.153\,\mathrm{eV}$~\citep[Tables~XII and XIV]{Schoneberg:2026vaf}. This extra freedom may therefore weaken the link between $H_0$ and $\sum m_\nu$ by changing the matter density preferred by the distance data at a given $H_0$.

The distinction between BAO and supernovae matters for this interpretation. When both $m_e$ and $\Omega_k$ are free, CMB+DESI gives an $H_0$ closer to the independent H0DN measurement, whereas adding DESDVK shifts $H_0$ downwards because the supernovae prefer a higher $\Omega_m$. Imposing H0DN restricts the extent to which the fit can accommodate that preference by lowering $H_0$ and raising $\Omega_{cb}$. A larger share of the matter density can then be supplied by neutrinos, while DESI limits how large that share can become by disfavouring the shortest drag horizons allowed by CMB+DESDVK+H0DN. This interplay explains why the full combination gives a positive mass peak with either CMB likelihood, although only the Planck-based combination excludes zero at $95\%$ credibility.

\section{Conclusions}
\label{sec:conclusions}

A larger electron mass at recombination has been proposed as a possible solution to the Hubble tension because it shifts recombination to a higher redshift, shortening the sound horizon and allowing a higher $H_0$ at the acoustic angle measured by the CMB~\citep{Hart:2019dxi,Sekiguchi:2020teg}. Our results show that the same change can also address the cosmological neutrino-mass tension. Even for flat geometry, the CMB+DESI and SPA+DESI bounds accommodate the minimum neutrino mass sums required by oscillation measurements for both normal and inverted ordering~\citep{Esteban:2024eli}. When spatial curvature is also free, the expansion rate inferred from either CMB combination with DESI agrees with the independent H0DN measurement at about the $2\sigma$ level, before the local prior is imposed~\citep{H0DN:2025lyy}.

The connection between these results can be understood by following how the inferred matter density changes as the sound horizon becomes shorter. To reproduce the DESI BAO distances, a shorter sound horizon at baryon drag requires a higher $H_0$. Along this direction, $h^2$ grows faster than the physical baryon and cold dark matter densities, so baryons and cold dark matter account for a smaller share of the total matter fraction inferred from late-time distances. Neutrinos can supply the difference. This explains why the usual anticorrelation between $H_0$ and $\sum m_\nu$ persists within narrow intervals of $m_e$, while marginalising over $m_e$ reverses its direction, as the intervals with larger $m_e$ favour both higher $H_0$ and larger neutrino masses~\citep{Schoneberg:2026vaf}. The reversal is already present in flat geometry without H0DN. When the local prior is subsequently imposed, it pulls $H_0$ upwards and shifts the neutrino-mass posterior towards larger values.

In a curved model, the $H_0$ inferred from CMB+DESI+DESDVK differs from the independent H0DN measurement by approximately $3.3\sigma$. When H0DN is imposed on this Planck-based combination, the joint fit gives $m_e/m_{e,0}=1.0422\pm0.0099$ and $\sum m_\nu=0.25^{+0.10}_{-0.13}\,{\rm eV}$. Conditional on the local prior, the inferred electron mass at recombination is therefore about $4\%$ larger than its present laboratory value, and the $95\%$ credible interval for the neutrino mass sum excludes zero while accommodating masses consistent with either ordering, even though no oscillation lower bound is imposed. The BAO distances constrain how large the neutrino mass can be. Without DESI, the curved CMB+DESDVK+H0DN fit allows a shorter sound horizon and gives $\sum m_\nu=0.70\pm0.23\,{\rm eV}$, a preference for nonzero mass at about $3\sigma$. Adding DESI restricts the shortest sound horizons and lowers the preferred neutrino mass, while zero remains outside the $95\%$ credible interval in both the flat and curved Planck-based fits. The strength of this preference depends on the CMB likelihood. With SPA, the full combination also gives a positive mass peak near $0.19\,{\rm eV}$, but yields a $95\%$ upper limit of $0.34\,{\rm eV}$.

The string-inspired construction discussed in Section~\ref{sec:model} gives a physical motivation for varying $m_e$ independently. In a split-fermion D-brane scenario, a displacement of the right-handed electron profile changes its overlap with the Higgs and left-handed electron profiles and hence the electron Yukawa coupling, while the moduli controlling the gauge couplings can remain stabilised~\citep{Arkani-Hamed:1999ylh,Blumenhagen:2006ci}. The quantity constrained by our analysis, $m_e/m_{e,0}$, is the observable consequence at recombination of such a displacement.

These results offer a complementary interpretation of the DESI indications discussed in the Introduction. Depending on the cosmological model and the data combination, the DESI distances have been associated with evolving dark energy, a negative effective neutrino mass, or nonzero spatial curvature~\citep{Craig:2024tky,DESI:2025zgx,Specogna:2025ufe}. In our analysis, a larger electron mass at recombination shortens the sound horizon, allowing the DESI distances to accommodate both a higher $H_0$ and a positive neutrino mass consistent with oscillation measurements while retaining a cosmological constant. This explanation has two observational consequences that can be tested independently. Small-scale CMB polarisation probes the change in recombination produced by a larger electron mass, while measurements of structure growth probe the scale-dependent suppression of clustering predicted for the neutrino masses inferred from the joint fit.
This provide natural targets for upcoming LSS surveys and CMB data from the Simons Observatory \citep{SimonsII2025}.

\textit{Note added.} The present work and~\cite{Giare:2026prep} were conceived and initiated independently, before some members of the two teams began collaborating. \cite{Giare:2026prep} investigates the cosmological preference for negative effective neutrino masses, comparing varying-electron-mass models with early dark energy to understand why the SH0ES calibration reverses this preference only in the former. Here we focus on whether a varying electron mass can simultaneously alleviate the Hubble and neutrino-mass tensions, exploring the role of spatial curvature and assessing the robustness of the preference for a nonzero physical neutrino mass across different datasets and CMB likelihoods. We also quantify the Bayesian evidence for these extensions and investigate the impact of the local Hubble constant determination from H0DN.

\section*{Acknowledgements}
H.C. is supported by T.D. Lee scholarship. EDV acknowledges support from the Royal Society through a Royal Society Dorothy Hodgkin Research Fellowship.
We acknowledge IT Services at The University
of Sheffield for the provision of services for High Performance
Computing. The work of LAA is supported by the U.S. National Science
Foundation (NSF Grant PHY-2412679), he 
 extends his appreciation to the Harvard Swampland Initiative for their warm hospitality and for providing a stimulating environment for productive discussions.

\section*{Data Availability}
The observational datasets and likelihoods used in this analysis are publicly available and are listed, with references to their respective releases, in Section~\ref{sec:methodology}.

\bibliographystyle{mnras}
\bibliography{references}

\appendix

\section{Additional posterior distributions}
\label{app:posteriors}

\begin{figure*}
\centering
\includegraphics[width=\textwidth,height=0.90\textheight,keepaspectratio]{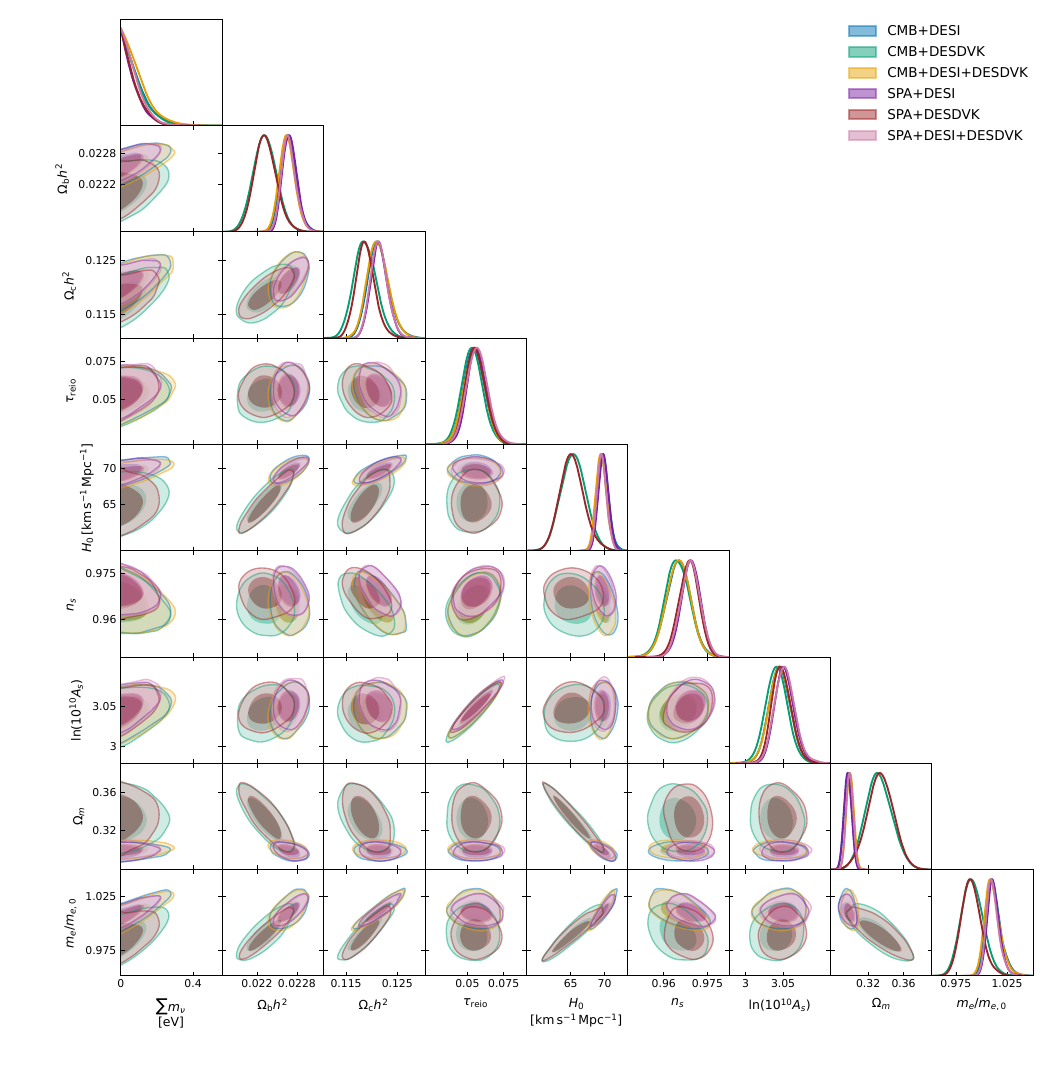}
\caption{Marginalised 1D and 2D posteriors for the cosmological parameters of the flat varying-$m_e$ model. The six data combinations pair either the Planck-based CMB likelihood or SPA with DESI, DESDVK, or both, without the H0DN prior on $H_0$.}
\label{fig:triangle-me-no-h0dn}
\end{figure*}

\begin{figure*}
\centering
\includegraphics[width=\textwidth,height=0.90\textheight,keepaspectratio]{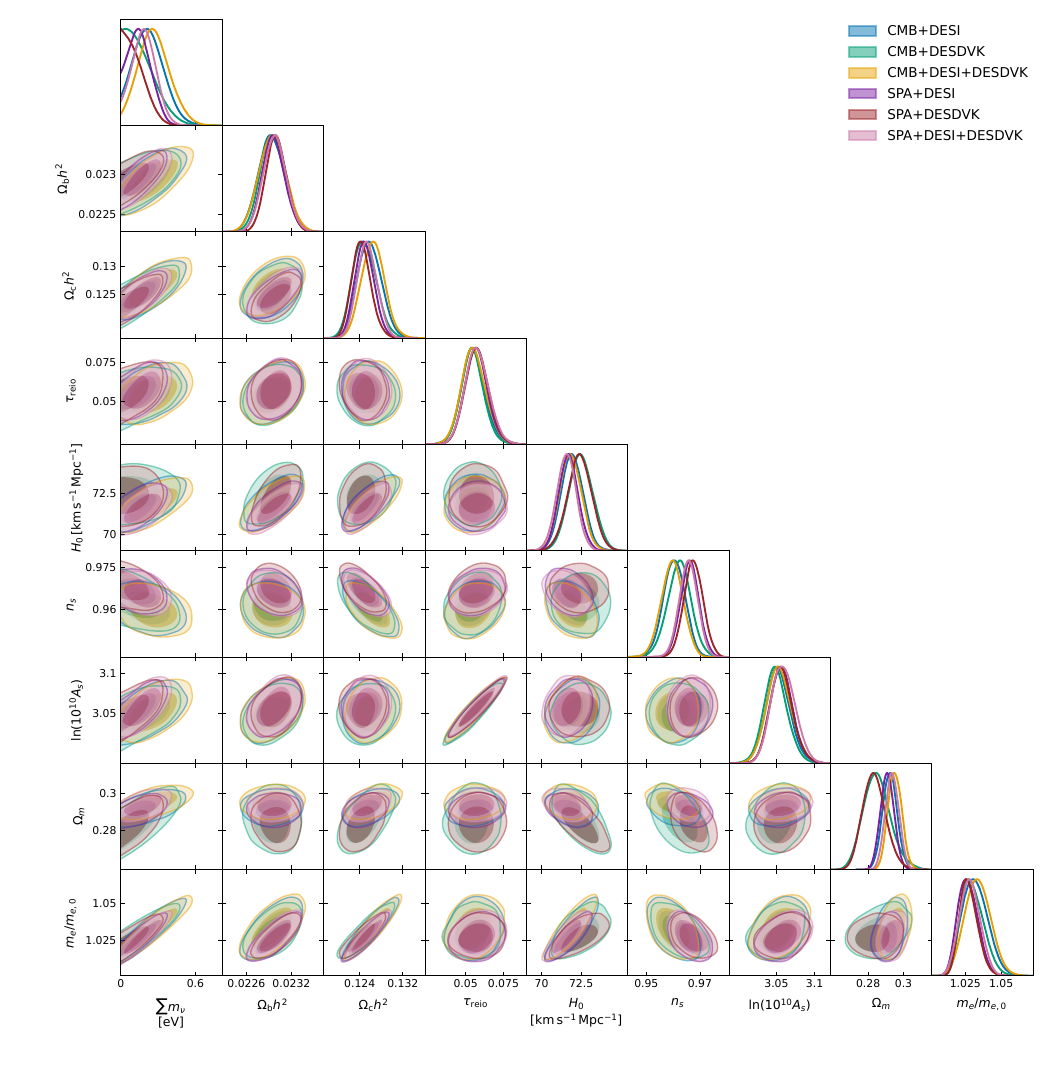}
\caption{As in Fig.~\ref{fig:triangle-me-no-h0dn}, with the H0DN prior on $H_0$ included in each fit.}
\label{fig:triangle-me-with-h0dn}
\end{figure*}

\begin{figure*}
\centering
\includegraphics[width=\textwidth,height=0.90\textheight,keepaspectratio]{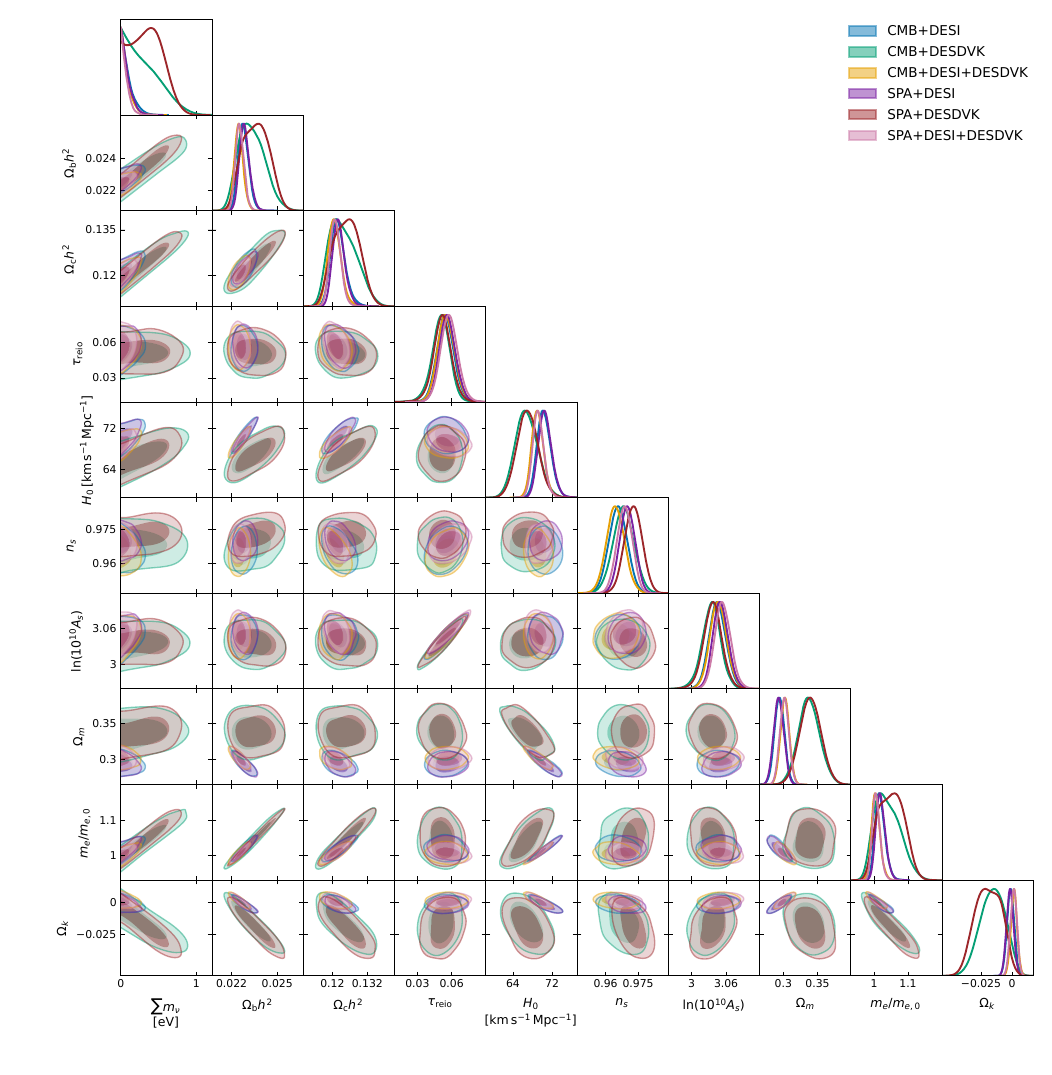}
\caption{As in Fig.~\ref{fig:triangle-me-no-h0dn}, for the $m_e+\Omega_k$ model with the electron mass at recombination and spatial curvature both free. All six fits exclude the H0DN prior on $H_0$.}
\label{fig:triangle-me-omegak-no-h0dn}
\end{figure*}

\begin{figure*}
\centering
\includegraphics[width=\textwidth,height=0.90\textheight,keepaspectratio]{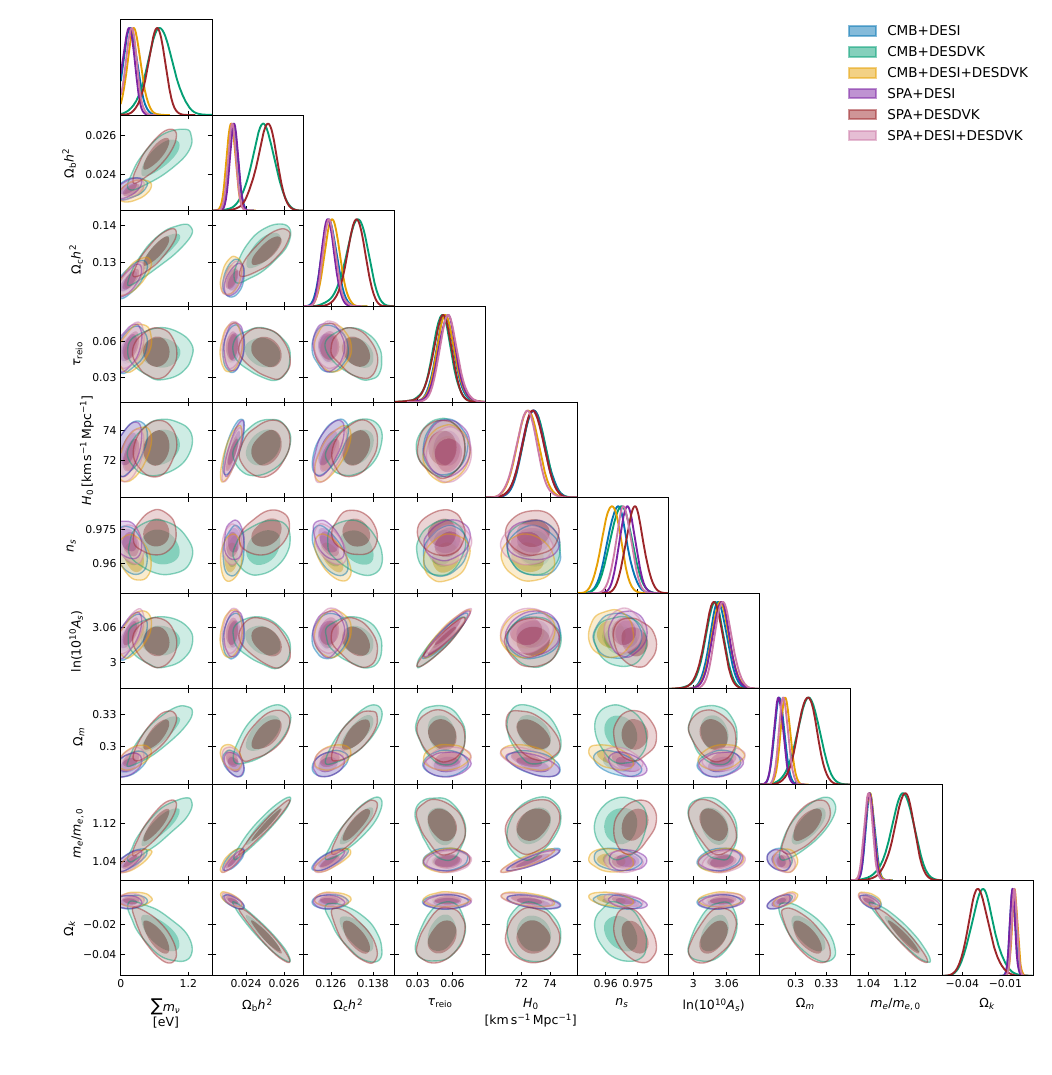}
\caption{As in Fig.~\ref{fig:triangle-me-no-h0dn}, for the $m_e+\Omega_k$ model with the H0DN prior on $H_0$ included in each fit.}
\label{fig:triangle-me-omegak-with-h0dn}
\end{figure*}

We present the full 1D and 2D marginalised posteriors for all six data combinations. Figures~\ref{fig:triangle-me-no-h0dn} and~\ref{fig:triangle-me-with-h0dn} show how the choice of data affects the constraints in the flat varying-$m_e$ model, while Figs.~\ref{fig:triangle-me-omegak-no-h0dn} and~\ref{fig:triangle-me-omegak-with-h0dn} show the corresponding results when spatial curvature is also free. Throughout this appendix, the first figure in each pair shows the fits without the H0DN prior on $H_0$, and the second shows the fits with it.

\begin{figure*}
\centering
\includegraphics[width=\textwidth,height=0.90\textheight,keepaspectratio]{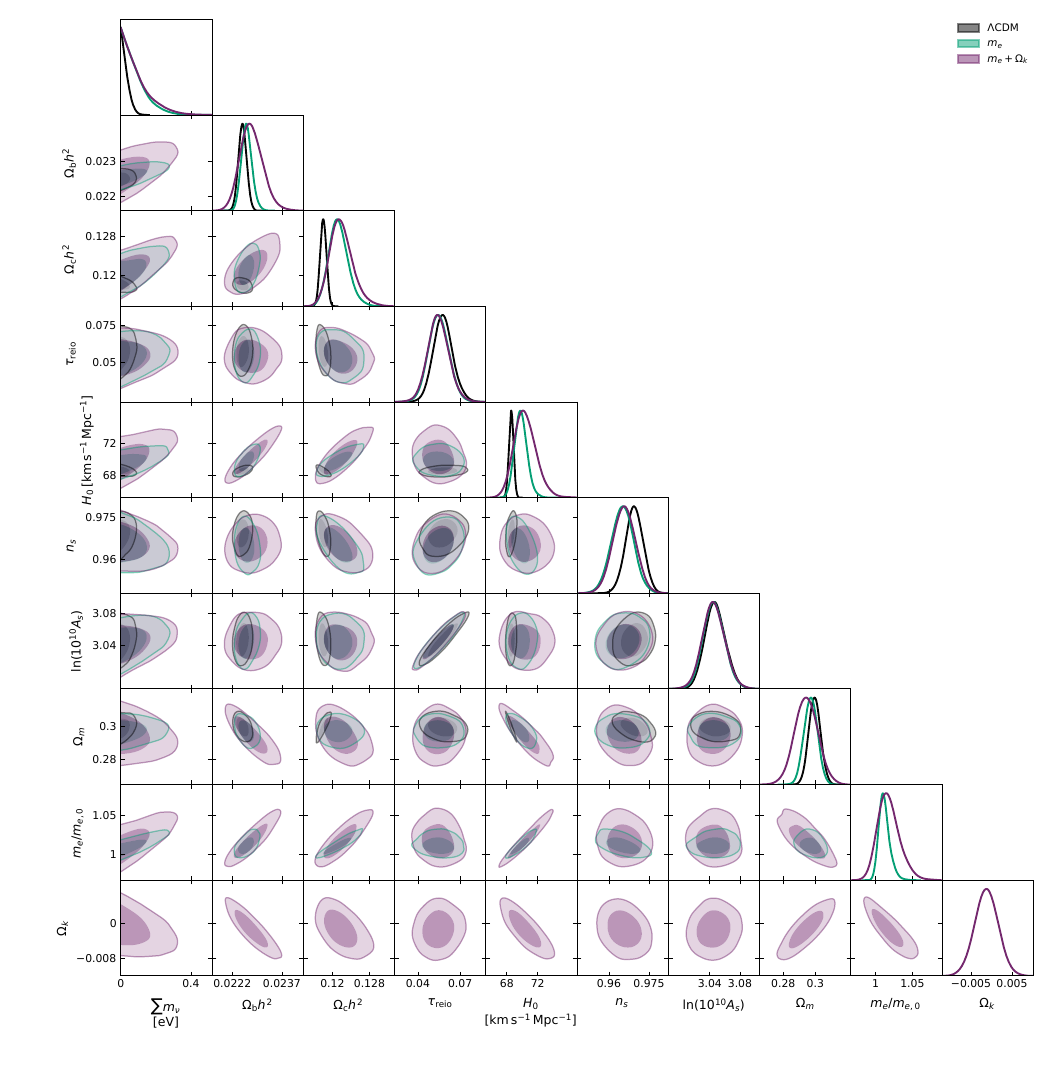}
\caption{As in Fig.~\ref{fig:triangle-models-cmb-no-h0dn}, using CMB+DESI without the H0DN prior on $H_0$.}
\label{fig:triangle-models-cmb-desi-no-h0dn}
\end{figure*}

\begin{figure*}
\centering
\includegraphics[width=\textwidth,height=0.90\textheight,keepaspectratio]{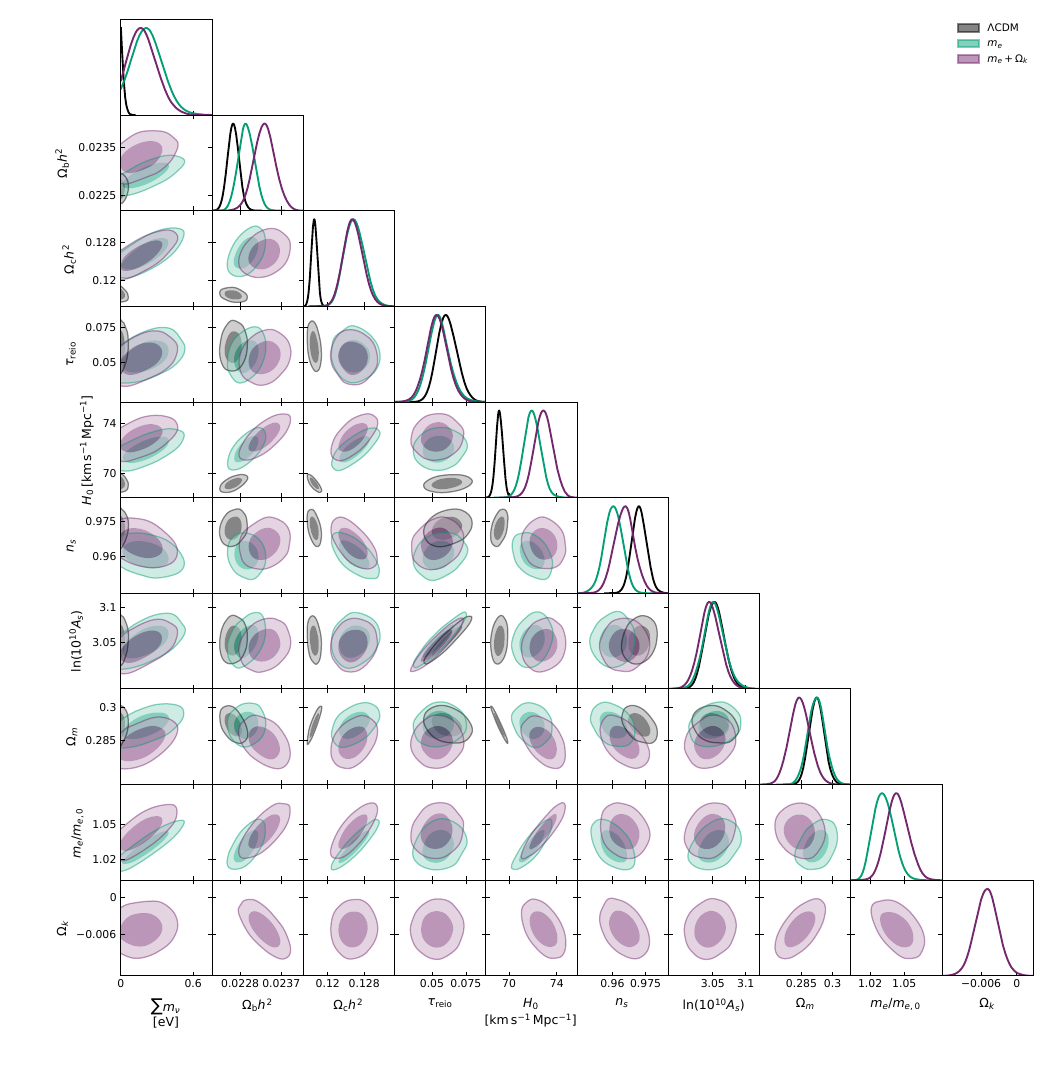}
\caption{As in Fig.~\ref{fig:triangle-models-cmb-no-h0dn}, using CMB+DESI with the H0DN prior on $H_0$.}
\label{fig:triangle-models-cmb-desi-with-h0dn}
\end{figure*}

\begin{figure*}
\centering
\includegraphics[width=\textwidth,height=0.90\textheight,keepaspectratio]{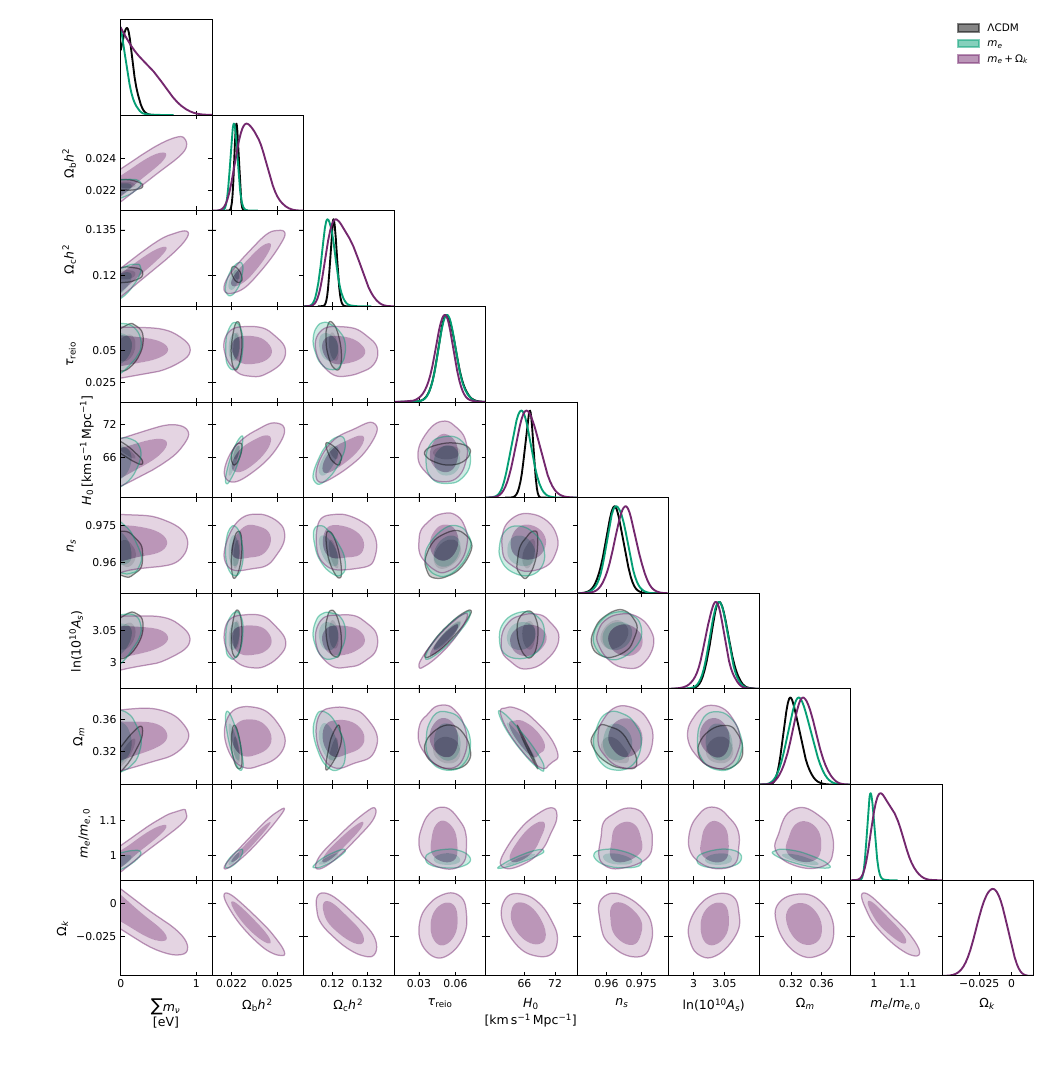}
\caption{As in Fig.~\ref{fig:triangle-models-cmb-no-h0dn}, using CMB+DESDVK without the H0DN prior on $H_0$.}
\label{fig:triangle-models-cmb-desdvk-no-h0dn}
\end{figure*}

\begin{figure*}
\centering
\includegraphics[width=\textwidth,height=0.90\textheight,keepaspectratio]{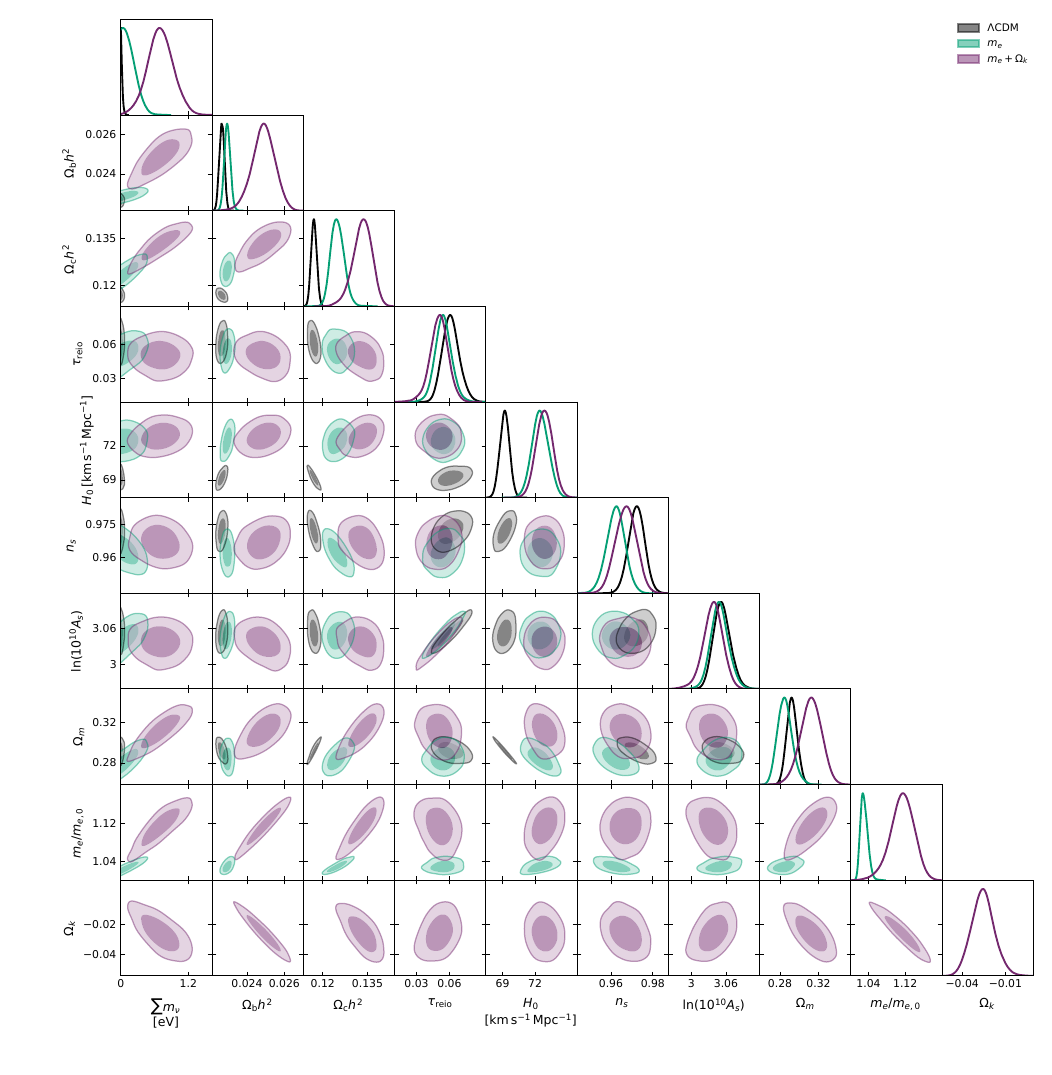}
\caption{As in Fig.~\ref{fig:triangle-models-cmb-no-h0dn}, using CMB+DESDVK with the H0DN prior on $H_0$.}
\label{fig:triangle-models-cmb-desdvk-with-h0dn}
\end{figure*}

\begin{figure*}
\centering
\includegraphics[width=\textwidth,height=0.90\textheight,keepaspectratio]{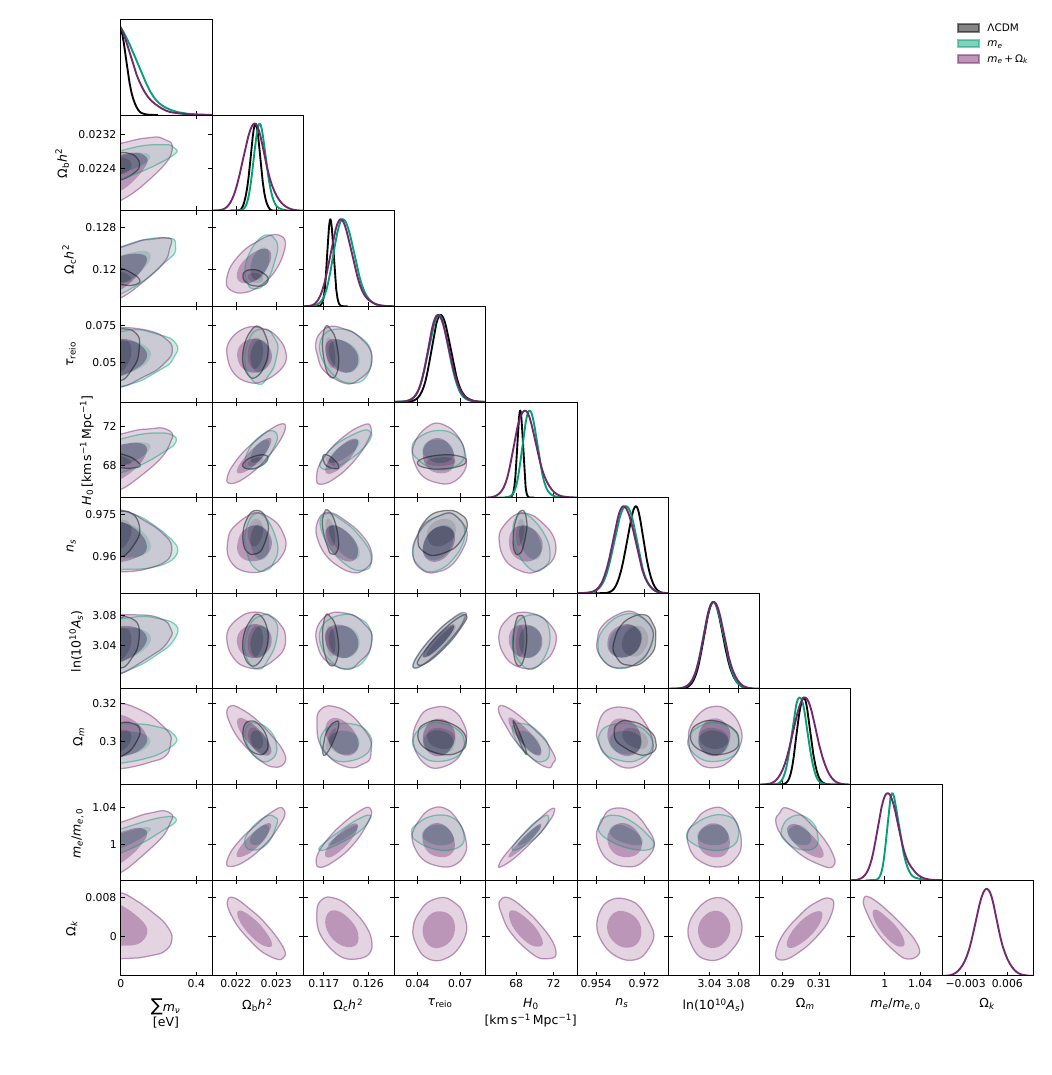}
\caption{Marginalised 1D and 2D parameter posteriors for the flat $\Lambda{\rm CDM}+\sum m_\nu$, flat varying-$m_e$, and $m_e+\Omega_k$ models using CMB+DESI+DESDVK without the H0DN prior on $H_0$.}
\label{fig:triangle-models-cmb-no-h0dn}
\end{figure*}

\begin{figure*}
\centering
\includegraphics[width=\textwidth,height=0.90\textheight,keepaspectratio]{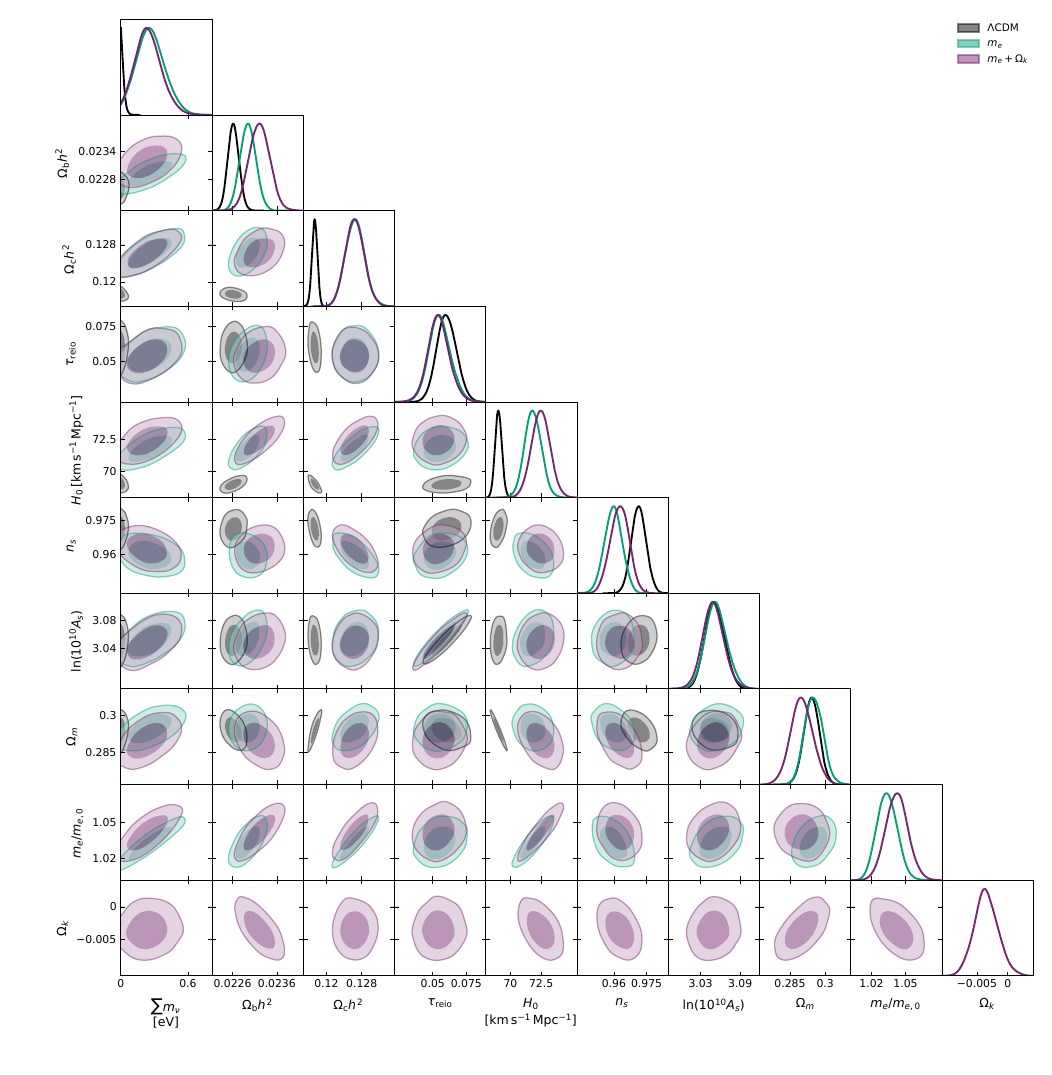}
\caption{As in Fig.~\ref{fig:triangle-models-cmb-no-h0dn}, with the H0DN prior on $H_0$ included in each fit.}
\label{fig:triangle-models-cmb-with-h0dn}
\end{figure*}

\begin{figure*}
\centering
\includegraphics[width=\textwidth,height=0.90\textheight,keepaspectratio]{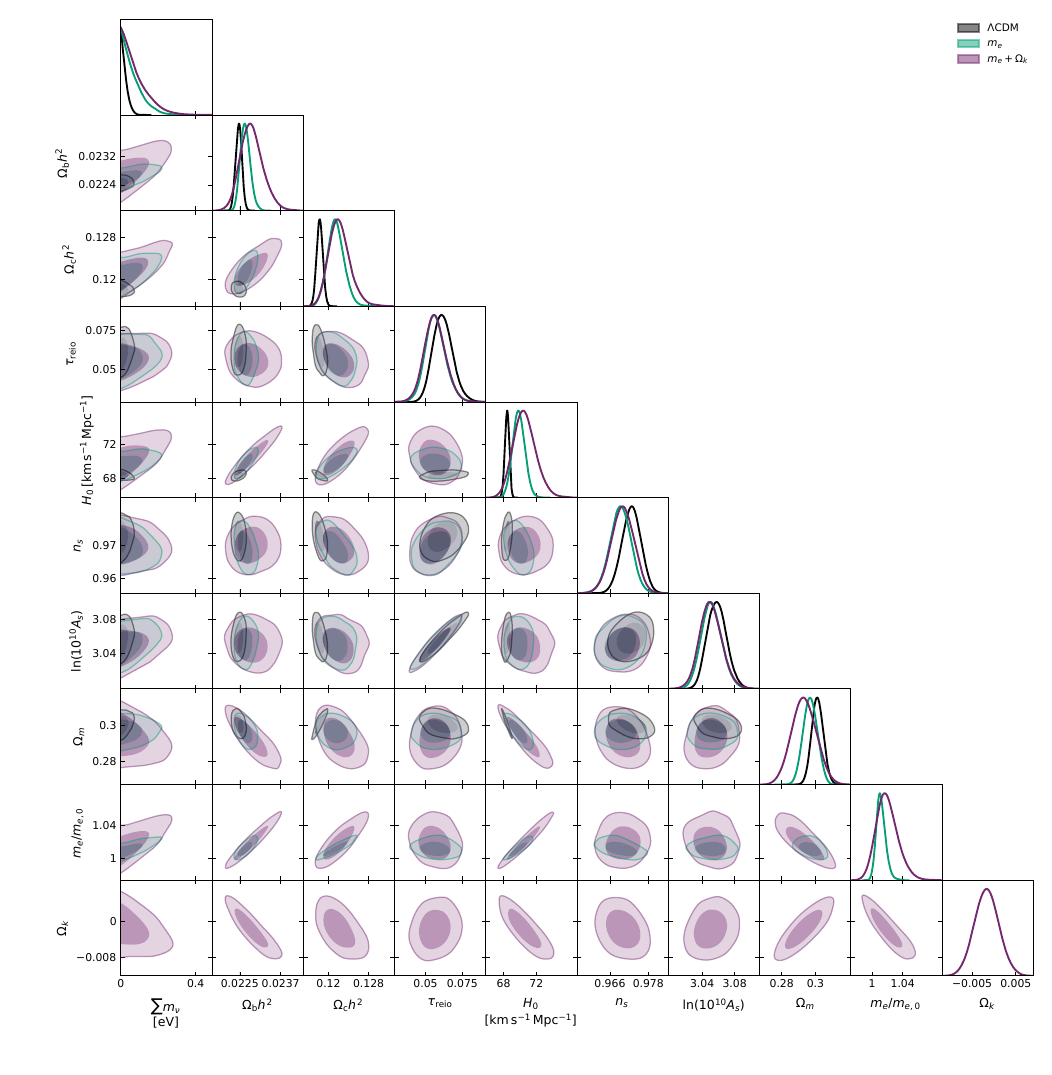}
\caption{As in Fig.~\ref{fig:triangle-models-cmb-no-h0dn}, using SPA+DESI without the H0DN prior on $H_0$.}
\label{fig:triangle-models-spa-desi-no-h0dn}
\end{figure*}

\begin{figure*}
\centering
\includegraphics[width=\textwidth,height=0.90\textheight,keepaspectratio]{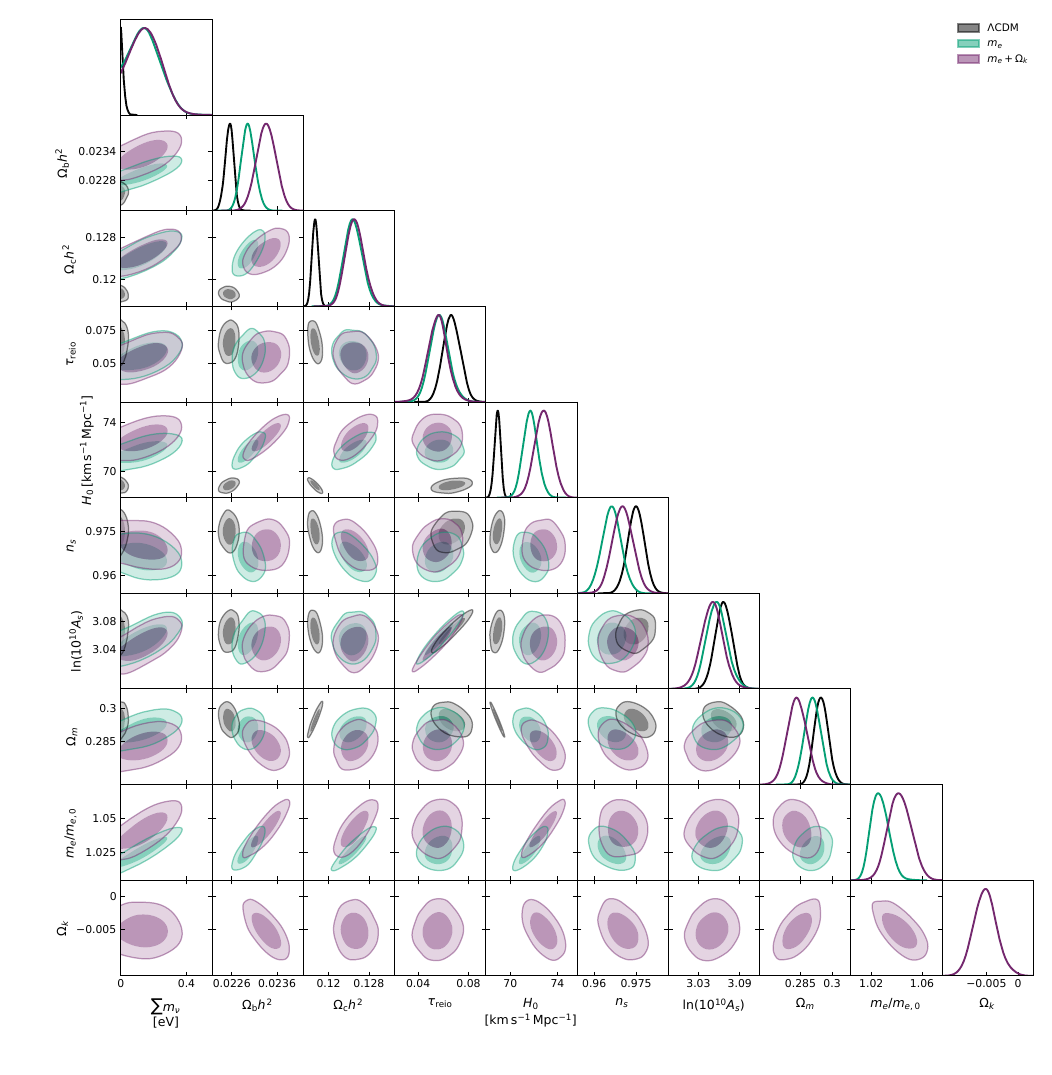}
\caption{As in Fig.~\ref{fig:triangle-models-cmb-no-h0dn}, using SPA+DESI with the H0DN prior on $H_0$.}
\label{fig:triangle-models-spa-desi-with-h0dn}
\end{figure*}

\begin{figure*}
\centering
\includegraphics[width=\textwidth,height=0.90\textheight,keepaspectratio]{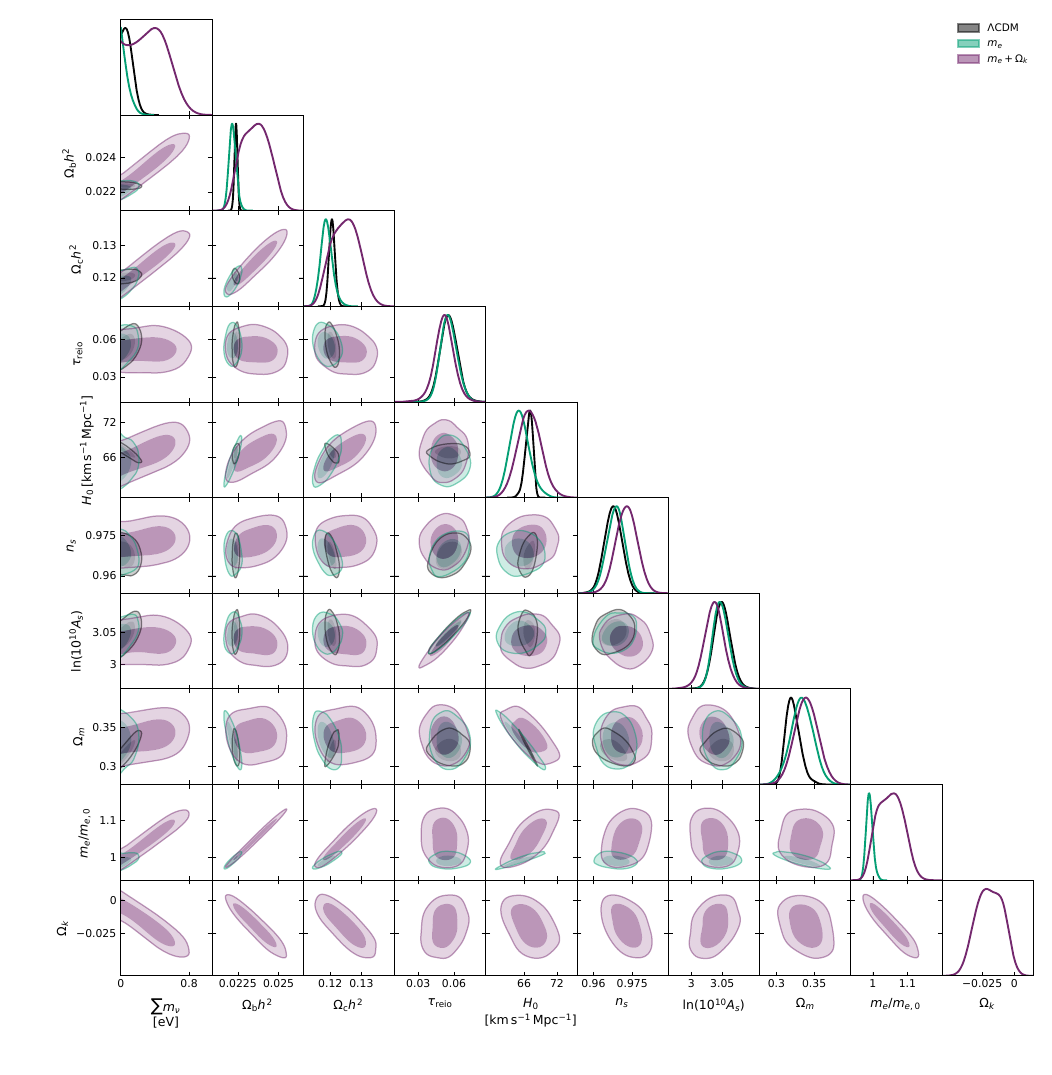}
\caption{As in Fig.~\ref{fig:triangle-models-cmb-no-h0dn}, using SPA+DESDVK without the H0DN prior on $H_0$.}
\label{fig:triangle-models-spa-desdvk-no-h0dn}
\end{figure*}

\begin{figure*}
\centering
\includegraphics[width=\textwidth,height=0.90\textheight,keepaspectratio]{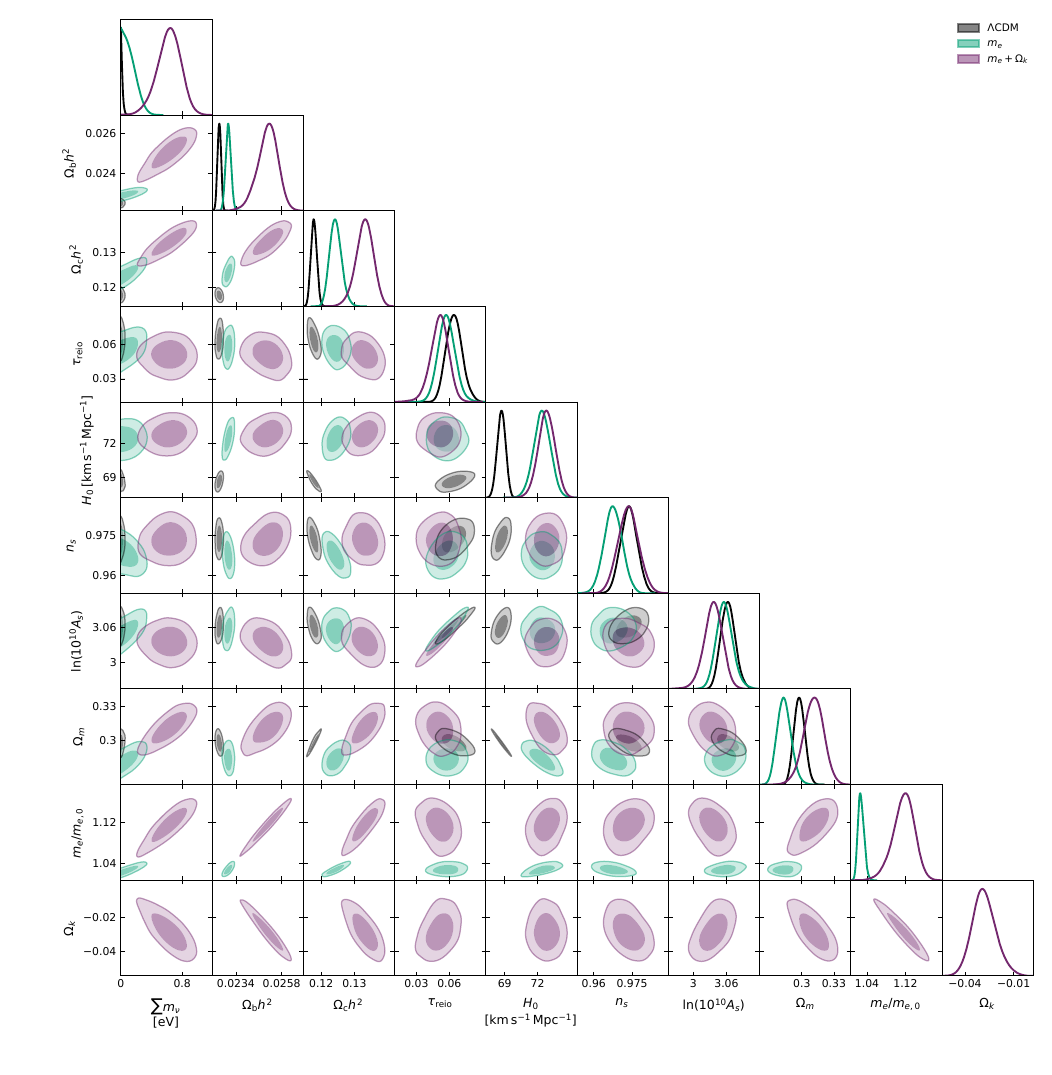}
\caption{As in Fig.~\ref{fig:triangle-models-cmb-no-h0dn}, using SPA+DESDVK with the H0DN prior on $H_0$.}
\label{fig:triangle-models-spa-desdvk-with-h0dn}
\end{figure*}

\begin{figure*}
\centering
\includegraphics[width=\textwidth,height=0.90\textheight,keepaspectratio]{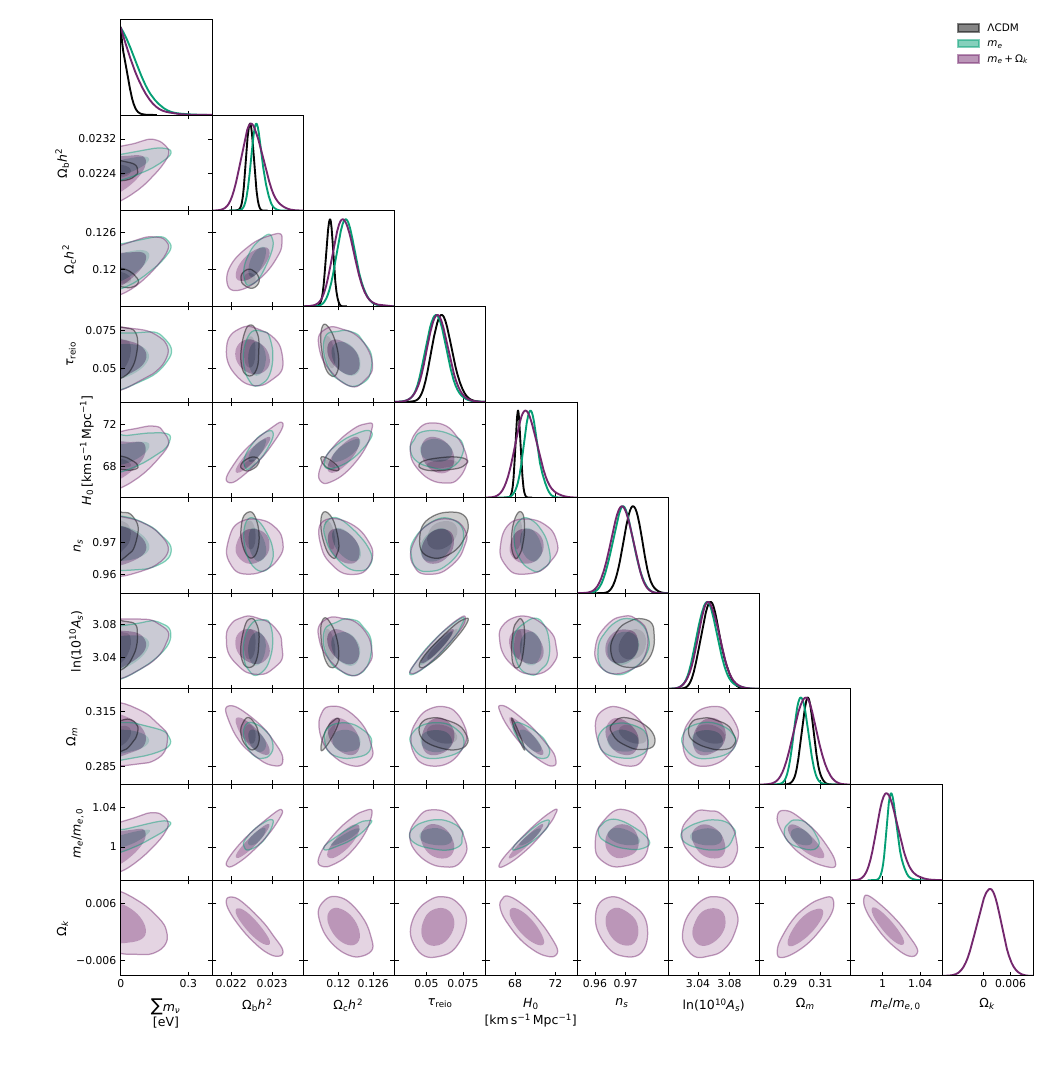}
\caption{As in Fig.~\ref{fig:triangle-models-cmb-no-h0dn}, using SPA+DESI+DESDVK without the H0DN prior on $H_0$.}
\label{fig:triangle-models-spa-no-h0dn}
\end{figure*}

\begin{figure*}
\centering
\includegraphics[width=\textwidth,height=0.90\textheight,keepaspectratio]{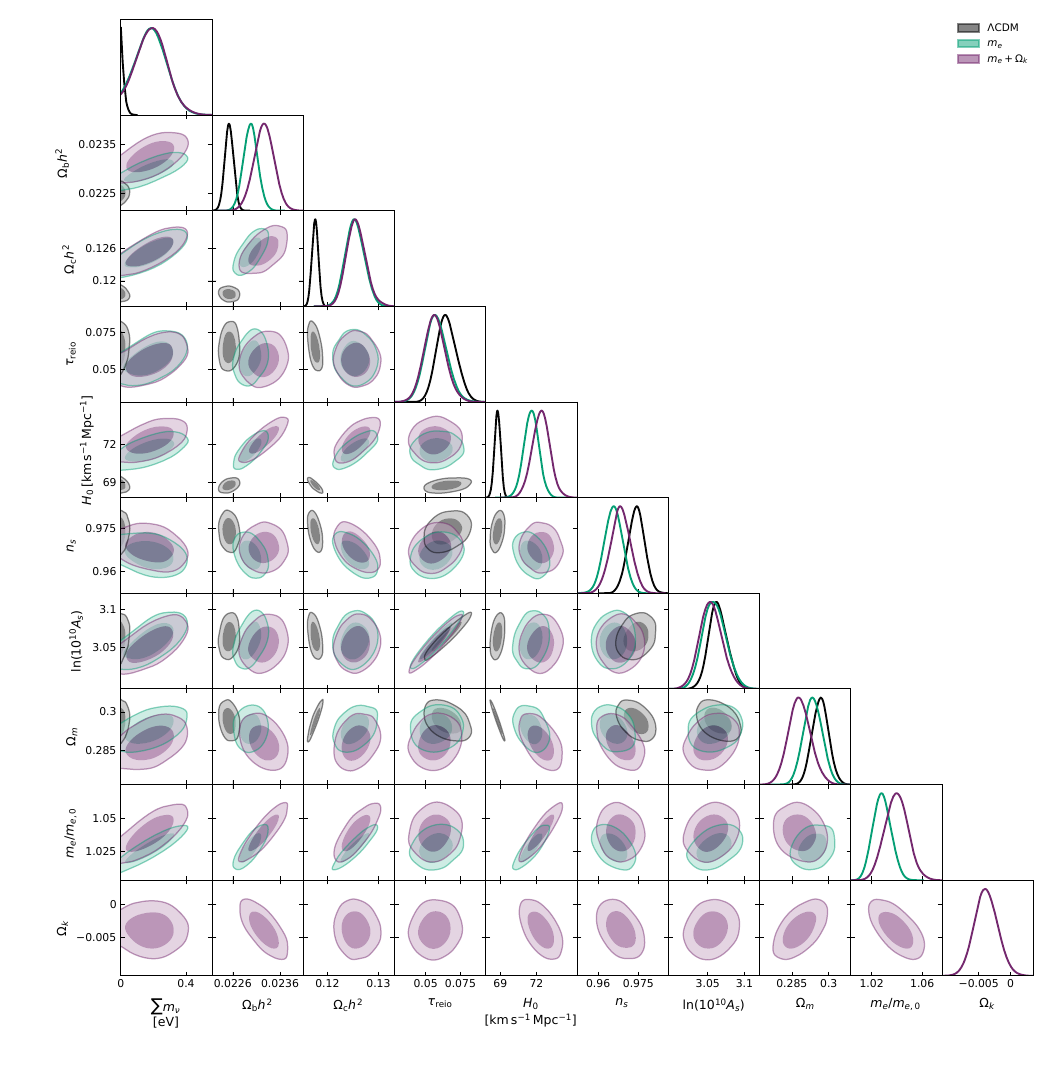}
\caption{As in Fig.~\ref{fig:triangle-models-cmb-no-h0dn}, using SPA+DESI+DESDVK with the H0DN prior on $H_0$.}
\label{fig:triangle-models-spa-with-h0dn}
\end{figure*}

The remaining figures compare the three cosmological models for each data combination. For the Planck-based CMB likelihood, we show the comparison with DESI (Figs.~\ref{fig:triangle-models-cmb-desi-no-h0dn} and~\ref{fig:triangle-models-cmb-desi-with-h0dn}), with DESDVK (Figs.~\ref{fig:triangle-models-cmb-desdvk-no-h0dn} and~\ref{fig:triangle-models-cmb-desdvk-with-h0dn}), and with both (Figs.~\ref{fig:triangle-models-cmb-no-h0dn} and~\ref{fig:triangle-models-cmb-with-h0dn}). The corresponding comparisons for SPA follow the same order: DESI (Figs.~\ref{fig:triangle-models-spa-desi-no-h0dn} and~\ref{fig:triangle-models-spa-desi-with-h0dn}), DESDVK (Figs.~\ref{fig:triangle-models-spa-desdvk-no-h0dn} and~\ref{fig:triangle-models-spa-desdvk-with-h0dn}), and their combination (Figs.~\ref{fig:triangle-models-spa-no-h0dn} and~\ref{fig:triangle-models-spa-with-h0dn}).

\bsp
\label{lastpage}
\end{document}